\documentclass{article}
\usepackage[T1]{fontenc}
\usepackage{microtype,graphicx,booktabs,tabularx}
\usepackage{amsmath,amssymb,mathtools}
\usepackage{xcolor}
\usepackage{hyperref}
\usepackage{placeins,float,needspace}
\ifdefined\HARPAnonymous
\usepackage{icml2027}
\else
\usepackage[preprint]{icml2027}
\fi
\ifdefined\HARPAnonymous
\hypersetup{pdfsubject={Anonymous manuscript}}
\else
\hypersetup{pdfsubject={Preprint}}
\fi
\icmltitlerunning{Reinforcement Learning for Rate-Compatible Code Design}
\newcommand{\HARP}{\textsc{HARP}}
\newcommand{\E}{\mathbb{E}}
\newcommand{\clip}{\operatorname{clip}}

\renewcommand{\today}{December 18, 2026}
\begin{document}
\twocolumn[
\icmltitle{Designing Rate-Compatible Code Families with Reinforcement Learning}
\begin{icmlauthorlist}
\icmlauthor{Siyuan Huang}{sjtu}
\icmlauthor{Yin Xu}{sjtu}
\icmlauthor{Xiaoyuan Li}{sjtu}
\icmlauthor{Wenjun Zhang}{sjtu}
\end{icmlauthorlist}
\icmlaffiliation{sjtu}{Cooperative Medianet Innovation Center, Shanghai Jiao Tong University, Shanghai 200240, China}
\icmlcorrespondingauthor{Yin Xu}{xuyin@sjtu.edu.cn}
\icmlkeywords{reinforcement learning, constrained graph construction, credit assignment, error-correcting codes}
\vskip 0.3in
]
\printAffiliationsAndNotice{}
\begin{abstract}
Wireless links need rate-compatible code families that balance reliability across rates with limited decoding computation. HARP\ifdefined\HARPAnonymous\else\begingroup\renewcommand{\thefootnote}{\fnsymbol{footnote}}\footnote{Project page: {\urlstyle{rm}\url{https://github.com/LittleYellow03/HARP}}.}\endgroup\fi{} addresses this constrained multi-objective problem through reinforcement learning, constructing low-density parity-check code families from a common core by sequential graph edits. A hierarchical policy selects legal edits, degrees, and connections under either extension alone or a broader construction rule that also permits check-node splitting. HARP trains this policy with prefix feedback that combines average and worst-case family performance along the shared construction history, while edge-count penalties guide decisions that control graph size. Experiments on long codes demonstrate improved finite-iteration decoding under both rules, while work--performance curves and mechanism ablations support the roles of prefix feedback and structural penalties in achieving favorable reliability--complexity trade-offs. HARP thus coordinates reliability and decoding cost across a complete compatible family under different construction rules.
\end{abstract}

\section{Introduction}
Wireless systems, including Wi-Fi and fifth-generation New Radio (5G NR), use low-density parity-check (LDPC) codes at multiple rates \citep{richardson2018,ieee80211}. New LDPC base graphs are also under study for sixth-generation (6G) data transmission \citep{ran1272026summary}. These applications motivate codes that maintain reliability across rates within practical decoding budgets. LDPC codes use sparse parity equations, represented by connections between check and variable nodes. Decoding passes messages along these connections, so their placement affects reliability when few iterations are available \citep{gallager1962,richardson2001}.

For links using incremental redundancy, the rates must also form a compatible code family. After a decoding failure, the sender transmits additional parity bits for the same message. Two codes may each decode reliably at their own rate yet prescribe different values for a parity bit already sent. Retransmission can append bits but cannot change that earlier value, so the two codes must be designed for compatibility \citep{nguyen2012rate}. A protograph describes the family compactly. Its nodes are copied, and its edges specify which copies can be connected in the full decoding graph. Each edit narrows the set of compatible graphs available at later rates. The design must therefore balance reliability across rates and decoding cost under compatibility constraints. Improving one rate can affect the others, while adding connections increases the work per iteration.

Classical construction methods use decoding thresholds to compare degree distributions or protographs \citep{richardson2001,liva2007}. To evaluate a finite code at a given iteration limit, one can instead run the target decoder and measure its block error rate (BLER) \citep{elkelesh2019ga}. The challenge is to use performance measurements across rates to guide one compatible design, improving reliability without an excessive increase in decoding work.

We propose \HARP{} (Hierarchical Action-Masked Reinforcement Learning for Rate-Compatible Protograph Construction). HARP jointly constructs code families from finite-iteration decoding measurements, linking each edit to the reliability of its affected prefixes and to its structural cost. Our main contributions are as follows.
\begin{itemize}
\item We formulate the joint construction of compatible long-code families as a constrained multi-objective reinforcement learning problem. A shared edit trajectory balances mean and worst-case reliability across rates with graph sparsity, using measured finite-iteration decoding performance. The policy acts on a compact protograph, whose size does not grow with the lifting factor.
\item We assign prefix contributions from average and worst-case family reliability along the shared edit history. Edge penalties guide mode and extension-degree decisions. Together, these signals guide where connections improve decoding and how many connections the family should use.
\item We evaluate long codes constructed by the learned HARP policy across rates, iteration limits, and both construction rules. Results show lower BLER and better reliability--cost trade-offs than classical and learning-based constructors, with substantially fewer matrix evaluations than baselines based on reinforcement learning. Ablations support the policy design through prefix-based credit assignment, edge-cost control, and learned splitting. Training and fresh-candidate evaluations further confirm reliable family generation before final selection.
\end{itemize}

\section{Related Work}
Classical LDPC design uses proxies for decoding performance to select graph structures. Density evolution helps select a degree distribution by estimating the decoding threshold for the ensemble of long codes it defines \citep{richardson2001}. Protograph extrinsic information transfer (EXIT) analysis distinguishes edge types to compare candidate base graphs by threshold \citep{liva2007}. Progressive edge growth adds edges one at a time, preferring connections that avoid short cycles \citep{hu2005}. Neither the asymptotic threshold nor the length of the shortest cycle directly gives the block error rate of a particular lifted code after a few iterations. Genetic search uses measured error rates to select matrices for mutation and crossover \citep{elkelesh2019ga}. This directly evaluates a finite code, but knowing how well a matrix decodes does not reveal which edits improve performance across rates.

Learning-based methods use decoding performance to guide updates to code structure. Neural decoders can generalize across codes \citep{choukroun2024foundation}, and joint encoder--decoder training optimizes both the code and its decoding rule \citep{choukroun2024linear}. \citet{cheng2025rate} learn rate-compatible code structures through differentiable encoding and decoding under prescribed puncturing patterns, although the scalability of this approach to longer codes remains limited. Gradient methods optimize factor graphs through belief propagation (BP) \citep{choukroun2024factor}, relaxed protographs through density evolution \citep{shutkov2026qde}, or binary parity-check matrices through quantized decoder gradients \citep{dufrene2025gqla}. For discrete design choices, reinforcement learning uses the outcome of decoding to update a construction policy. \citet{huang2020coding}, for example, learn a nested sequence of information positions for polar codes from decoder feedback.

In reinforcement learning (RL) for LDPC construction, the policy chooses connections in a parity-check matrix using decoder feedback. The graph neural network (GNN) auto-encoder uses deep reinforcement learning (DRL) to jointly train a code designer and a neural decoder \citep{tian2025gnn}. Another policy adds edges to an empty matrix to produce a library indexed by edge count, using masks that can enforce rate-compatible structures \citep{lee2026zerocode}. Both studies focus on short codes without jointly optimizing decoding performance across a rate-compatible family. Building on rate-compatible extension \citep{nguyen2012rate,richardson2018}, HARP treats reliability across rates and decoding cost as coupled design objectives. It learns shared edits on a protograph whose size stays fixed as lifting increases code length.

Constructive learning provides established tools for feasible graph search: sequential policies and masks \citep{kool2019attention,huang2020mask}, factored or reordered decisions \citep{singh2026divide,goudet2026order}, hierarchical actions \citep{butbaia2026hierarchical}, and evaluation or preference learning \citep{lee2024greedy,pan2025preference}. HARP organizes these tools around two distinct learning signals: prefix-specific reliability credit for graph construction and structural credit for the choices that determine edge count.

\begin{figure*}[!t]
 \centering\includegraphics[width=.78\textwidth]{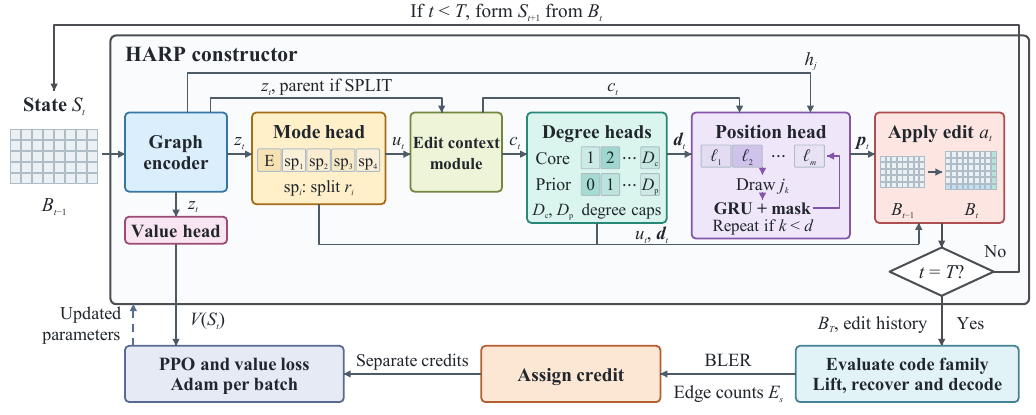}
 \caption{\HARP{} constructs a rate-compatible family in $T$ edits. Shading shows illustrative probabilities for legal candidates. $\mathrm E$ extends the graph, and $\mathrm{sp}_i$ splits parent $r_i$. $D_{\mathrm c}$ and $D_{\mathrm p}$ are the core and prior-parity degree caps. For each column group, $\ell_1,\ldots,\ell_m$ index eligible columns and $d$ sets the number of draws. At $t=T$, the evaluator uses $B_T$ and the edit history to obtain BLER and base-graph edge counts $E_s$ for the evaluated codes. PPO denotes proximal policy optimization; GRU denotes a gated recurrent unit.}
 \label{fig:method}
\end{figure*}

\section{Preliminaries}
Rate-compatible codes protect the same message with increasing redundancy. We introduce their representation and decoding, then the graph operations that preserve compatibility.

\subsection{LDPC Codes and Tanner Graphs}
A binary linear code maps a $k$-bit message $\boldsymbol u$ to an $n$-bit codeword $\boldsymbol x$ using a generator matrix $G\in\{0,1\}^{k\times n}$. A parity-check matrix $H\in\{0,1\}^{m\times n}$ defines $m$ parity constraints that valid codewords satisfy and the decoder uses for recovery:
\begin{equation}
 \boldsymbol x=\boldsymbol uG,\qquad H\boldsymbol x^\top=0,\qquad GH^\top=0.
 \label{eq:encoding}
\end{equation}
Operations are over the binary field, with exclusive OR (XOR) addition. The code dimension is $k=n-\operatorname{rank}(H)$ and its rate is $R=k/n$. An LDPC code has sparse $H$ \citep{gallager1962}.

The Tanner graph is a bipartite representation of the same constraints: columns of $H$ correspond to variable nodes representing bits, and rows correspond to check nodes representing parity equations. An edge connects check node $i$ to variable node $j$ exactly when $H_{ij}=1$. A node's degree is the number of edges connected to it. This graph describes the code itself, whereas a protograph is the smaller template used to construct it (Section~\ref{sec:protographs}).

\subsection{Iterative Decoding}
After modulation and transmission, the receiver converts noisy codeword observations into bit log-likelihood ratios (LLRs) $\ell_j$. Positive LLRs indicate that zero is more likely than one. BP uses the parity constraints in Equation~\ref{eq:encoding} to refine bit estimates through message passing \citep{richardson2001}. Variable nodes combine channel LLRs with incoming check-node messages, while check nodes compute messages from their parity equations. One iteration is a full round of message updates across the graph. After iteration $l$, the sign of the combined LLR $L_j^{(l)}$ determines the bit estimate $\hat x_j^{(l)}$:
\begin{equation}
 L_j^{(l)}=\ell_j+\sum_{i\in\mathcal N(j)}r_{i\to j}^{(l)},\qquad
 \hat x_j^{(l)}=\mathbf1\{L_j^{(l)}<0\}.
\end{equation}
Here $\mathcal N(j)$ lists the checks connected to variable $j$, $r_{i\to j}^{(l)}$ is the message from check $i$ to $j$, and $\mathbf1\{\cdot\}$ equals one when its condition holds and zero otherwise.

Normalized min-sum (NMS) simplifies BP check-node updates using the sign product and a scaled minimum magnitude of the other incoming messages \citep{chen2005minsum}. Layered scheduling processes check nodes sequentially, using new messages in subsequent updates within the same iteration \citep{hocevar2004layered}. Under an iteration limit $I$, graph structure affects both BLER and the number of edge updates required for decoding.

\begin{figure*}[!t]
 \centering\includegraphics[width=.78\textwidth]{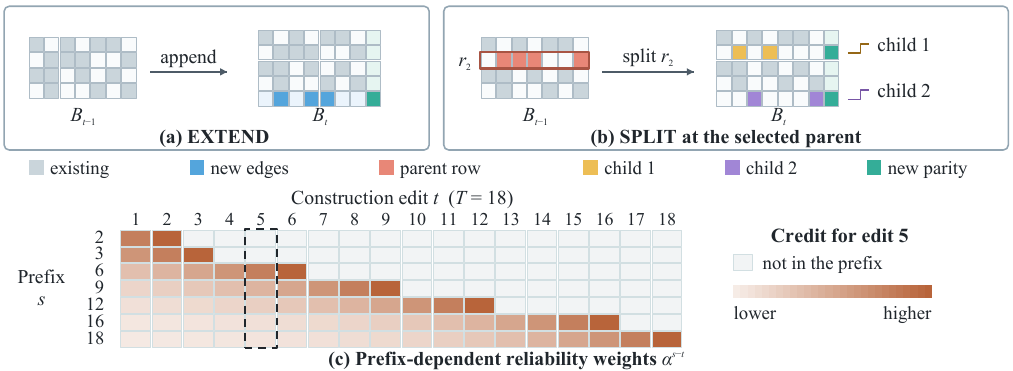}
 \caption{Graph edits and prefix reliability credit. (a) EXTEND adds a check and a parity variable. (b) SPLIT partitions parent row $r_2$'s edges and connects both children to the new parity variable. Eliminating it restores the parent constraint. (c) In our $T=18$ example, prefix $s$ weights edit $t$ by $\alpha^{s-t}$ for $t\leq s$ and zero otherwise. The outlined column marks the five terms of $G_5^F$ in Equation~\ref{eq:credit-action-five}.}
 \label{fig:family}
\end{figure*}

\subsection{Protographs and Rate Compatibility}\label{sec:protographs}
A protograph, or base graph (BG), is a compact template for a larger Tanner graph \citep{liva2007,richardson2018}. For a binary base matrix $B\in\{0,1\}^{m_b\times n_b}$, quasi-cyclic lifting with factor $Z$ replaces each one by a $Z\times Z$ cyclic permutation matrix and each zero by a zero block, giving $H$ dimensions $m_bZ\times n_bZ$. Lifting creates $Z$ copies of each base-graph node, and cyclic shifts specify their connections.

Starting from a core $B_0$, rate-compatible extension adds a check node and a parity variable at each step \citep{nguyen2012rate}. At the bit level, it appends a parity bit $p$ to an existing codeword $\boldsymbol x$ without changing its bits:
\begin{equation}
 H'=\begin{bmatrix}H&0\\\boldsymbol a^\top&1\end{bmatrix},\qquad
 p=\boldsymbol a^\top\boldsymbol x^\top.
\end{equation}
The binary vector $\boldsymbol a$ selects the bits whose XOR determines $p$. A new base-graph row and column add $Z$ check nodes and $Z$ bits after lifting. After $s$ steps, $B_s$ has size $(m_b+s)\times(n_b+s)$ and nominal rate $(n_b-m_b)/(n_b+s)$, assuming independent lifted parity equations and no puncturing.

Compatibility also permits check-node splitting, an operation adopted in the Third Generation Partnership Project (3GPP) framework for new 6G LDPC base graphs \citep{ran1272026summary}. It replaces one check node with two, assigns each a nonempty group of its original connections, and connects both to a new parity variable. XOR of their two equations cancels the shared variable and recovers the original constraint, preserving compatibility without requiring nested submatrices. A construction prefix denotes the first $s$ edits and the graph $B_s$ they produce. Designing the family requires choosing these edits and compatible lifting shifts so that the resulting codes decode reliably across rates.

\section{HARP}
HARP combines a graph encoder, a hierarchical construction policy, and an actor--critic learning algorithm that uses prefix reliability and structural feedback to improve decoding reliability and reduce decoding cost (Figure~\ref{fig:method}).

\subsection{Sequential Family Construction}
Starting from an $m_0\times n_0$ core $B_0$, HARP constructs a code family in one trajectory of $T$ graph edits. Each edit adds one check node and one parity variable under the compatibility rules of Section~3. The target dimensions $(m_0+T)\times(n_0+T)$ therefore determine $T$. At step $t$, the policy observes state $S_t$, comprising the current graph $B_{t-1}$ and construction statistics, and samples an edit $a_t$ to produce $B_t$.

The prefixes share the same $k_0=n_0-m_0$ information variables. Under the assumptions in Section~3, we evaluate a subset $\mathcal S$ of prefix lengths with nominal rates
\begin{equation}
 R_s=\frac{k_0}{n_0+s},\qquad s\in\mathcal S\subseteq\{1,\ldots,T\}.\label{eq:rates}
\end{equation}
After edit $T$, HARP lifts the final graph $B_T$ and uses the edit history $\mathcal M$ to recover the matrices $H_s$. Decoding estimates BLER, and $E_s$ counts edges in the base graph of prefix $s$. Feedback from a batch of trajectories updates the policy for subsequent constructions (Sections~4.3--4.5).

\subsection{Hierarchical Construction Policy}
Each edit selects a mode, degrees, and column positions. A shared bipartite graph-attention encoder maps $S_t$ to a graph summary $z_t$ and node embeddings, including $h_j$ for column $j$. The mode and value heads read $z_t$.

The mode head samples $\mathrm E$ to extend the graph or $\mathrm{sp}_i$ to split a legal parent $r_i$ (Figure~\ref{fig:family}). The edit-context module combines $z_t$, the sampled mode embedding, and the parent-row embedding for SPLIT to form $c_t$. Given $c_t$, the degree heads choose connection counts for core and previously added parity columns. The position head uses these counts, $c_t$, and the column embeddings to sample the columns. The masks set the degree caps $D_{\mathrm c}$ and $D_{\mathrm p}$ according to the state and mode. SPLIT divides the parent's core edges into two nonempty groups and uses no prior parity columns. In the SPLIT family, an EXTEND edit can also connect to eligible parity columns introduced by earlier splits. The EXTEND-only setting masks out SPLIT modes. The policy $\pi_{\phi,\theta}$ assigns a probability to each feasible complete edit $a_t=(u_t,\boldsymbol d_t,\boldsymbol p_t)$, with factorization
\begin{align}
 \pi_{\phi,\theta}(a_t\mid S_t)&=\pi_{\phi,\theta}(u_t\mid S_t)
 \pi_{\phi,\theta}(\boldsymbol d_t\mid u_t,S_t)\notag\\
 &\quad\cdot\pi_{\phi,\theta}(\boldsymbol p_t\mid\boldsymbol d_t,u_t,S_t).
\end{align}
Here $u_t$, $\boldsymbol d_t$, and $\boldsymbol p_t$ are the sampled mode, degrees, and column positions, and $\phi$ and $\theta$ are graph encoder and policy-head parameters.

The position head samples columns autoregressively, separately for the initial core and previously added parity columns. In each group, the sampled degree $d$ sets the number of column draws. Each drawn column identifies a variable node to connect to the new check node under the selected edit. To condition successive draws on earlier choices, a query $q_k$ scores the available column embeddings at draw $k$. Masked softmax defines the sampling distribution, and a gated recurrent unit (GRU) updates the query after sampling:
\begin{equation}
\begin{aligned}
 p_k(j)&=\frac{\exp(\eta_{k,j})}{\sum_{j^{\prime}\in\mathcal A_k}\exp(\eta_{k,j^{\prime}})},\quad j\in\mathcal A_k,\\
 j_k&\sim p_k,\qquad q_{k+1}=\operatorname{GRU}_{\theta}(h_{j_k},q_k).
\end{aligned}
\label{eq:position-sampling}
\end{equation}
Here $\mathcal A_k$ is the legal column set, $\eta_{k,j}$ is column $j$'s pre-softmax score, and $h_{j_k}$ is the sampled column's embedding. Columns outside $\mathcal A_k$ have zero probability. The initial query is projected from $c_t$. After each draw, $\mathcal A_{k+1}=\mathcal A_k\setminus\{j_k\}$ prevents repeated connections. The $d$ draws reuse the graph encoding. Appendix~\ref{app:implementation} specifies the network interfaces.

\subsection{Prefix Reliability Feedback}
Once a trajectory has produced a code family, decoding its lifted prefixes provides training feedback for the construction policy. Each code in Equation~\ref{eq:rates} is decoded at specified iteration budgets and signal-to-noise ratios (SNRs). These combinations define the operating points $c\in\mathcal C$. At each point $c$, the measured BLER is compared with a fixed reference BLER obtained at the same rate and block length under the same decoding settings. Its relative reliability is scored as
\begin{equation}
 \widetilde P_c=\frac{n_c+1/2}{N_c+1},\qquad
 g_c=20\ln\frac{\widetilde P_c^{\rm ref}}{\widetilde P_c}.
\end{equation}
Here $n_c$ counts erroneous frames in $N_c$ trials, $\widetilde P_c$ estimates BLER, and $\widetilde P_c^{\rm ref}$ is the fixed reference BLER estimate. Smoothing keeps the score finite at zero observed errors. At a given operating point, a larger $g_c$ indicates lower BLER and hence better decoding performance. To improve reliability across the family while retaining pressure on its weakest operating point, HARP combines mean and worst-case relative performance:
\begin{equation}
 J_F=\frac{1}{2|\mathcal C|}\sum_{c\in\mathcal C}g_c+\frac12\min_{c\in\mathcal C}g_c.
 \label{eq:family}
\end{equation}
Here $|\mathcal C|$ counts operating points. The mean rewards improvement across them, while the minimum targets the weakest relative performance.

The next step is to connect this family score to individual construction decisions. Each prefix retains its contribution to the average in $J_F$. The worst-case contribution goes to the prefix containing the minimum-scoring operating point. If several operating points tie for the minimum, they share this contribution equally. Summing these contributions within prefix $s$ gives $F_s$ (Appendix~\ref{app:credit}). HARP assigns these contributions according to the construction history, giving $F_s$ to the edits that form prefix $s$. Action $t$ receives reliability credit
\begin{equation}
 G_t^F=\sum_{\substack{s\in\mathcal S\\s\geq t}}\alpha^{s-t}F_s,
 \qquad\alpha=0.8.
 \label{eq:credit}
\end{equation}
This allocation links the family-average and worst-case terms in $F_s$ to the shared construction history. For example, action 5 receives contributions from prefixes 6 through 18 in $\mathcal S$, but not from prefixes 2 and 3 (Figure~\ref{fig:family}). The factor $\alpha^{s-t}$ gives greater weight to nearer prefixes, where fewer subsequent edits intervene. Each decoding result thus guides multiple edits without additional decoder evaluations. Appendix~\ref{app:credit} derives $F_s$, explains the family-level dependence of its minimum term, and defines terminal credit, which assigns $J_F$ to every action. Appendix~\ref{app:implementation} describes compatible lifting.

\begin{figure*}[!t]
 \centering\includegraphics[width=.68\textwidth]{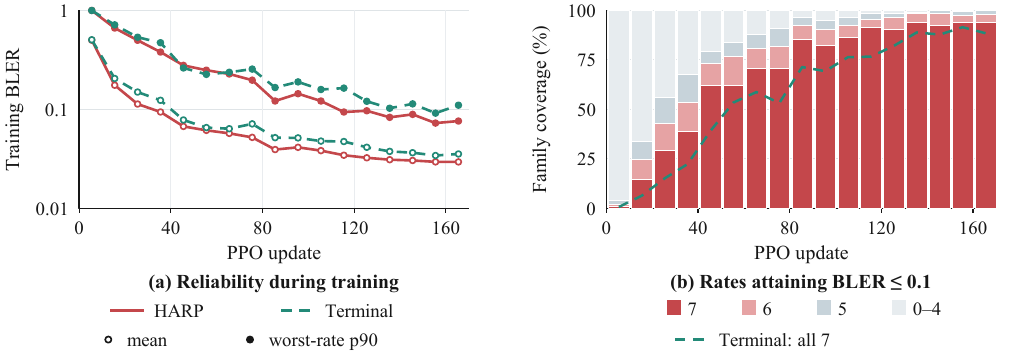}
 \caption{Learning across seven rates at fixed, condition-specific SNRs. (a) Mean BLER, averaged equally over seven rates and four iteration limits (open markers), and the $90$th percentile of worst-rate BLER (filled markers). (b) Fraction of cases attaining BLER $\leq0.1$ at seven, six, five, or fewer rates. The dashed curve shows the terminal-credit ablation's fraction attaining all seven, directly comparable to the red portion of each HARP bar. Each point summarizes ten policy updates. Appendix~\ref{app:policy-quality} gives the sampling details.}
 \label{fig:policy-quality}
\end{figure*}

\subsection{Structural Feedback for Decoding Cost}
Additional graph connections support message exchange but increase work per iteration. HARP balances this trade-off by combining reliability feedback with an edge-count penalty. For the new base-graph design under study for 6G with $k_0=44$ information columns, the mean decoding work per payload bit is \citep{ran1272026summary}:
\begin{equation}
 C_{\mathrm{mean}}(s,I)=\frac{ZE_s\bar I_s}{44Z-24}.\label{eq:mean-work}
\end{equation}
Here $E_s$ counts base-graph edges, $Z$ is the lifting factor, and $\bar I_s\leq I$ averages actual iterations under limit $I$. The payload excludes the $24$-bit cyclic redundancy check (CRC). Each iteration updates $ZE_s$ edges, so HARP penalizes edges beyond a fixed reference edge count at the same prefix:
\begin{equation}
 \varphi_s=-\lambda_1[\Delta E_s]_+-\lambda_2[\Delta E_s-M]_+.
\end{equation}
Here $\Delta E_s=E_s-E_s^{\rm ref}$ denotes the edge-count difference, with $E_s^{\rm ref}$ the reference edge count at prefix $s$. We use $[x]_+=\max(x,0)$, and $M,\lambda_1,\lambda_2\geq0$. The first $M$ edges beyond $E_s^{\rm ref}$ each cost $\lambda_1$; further edges cost $\lambda_1+\lambda_2$. As with $J_F$, the family structural score combines the mean and minimum of $\varphi_s$.

To assign structural credit, HARP compares the family structural score with scores obtained by switching between EXTEND and SPLIT where permitted, exchanging their positions in the trajectory, or subtracting an EXTEND edit's selected connections from the edge count. These comparisons use edge counts without constructing or decoding alternative codes. When existing decoding results show a reliability loss beyond a specified tolerance relative to the reference BLER, HARP downweights the type and order comparisons affecting those prefixes. This reduces the pressure to save edges where reliability is already poor (Appendix~\ref{app:credit}).

\subsection{Policy Optimization and Code Selection}
After collecting a batch of trajectories, HARP updates the construction policy using the reliability and structural credits from Sections~4.3 and~4.4. We use proximal policy optimization (PPO, \citealp{schulman2017ppo}): its clipped objective discourages large policy changes while allowing multiple optimization passes over each batch of costly decoder evaluations.

The value head output $V(S_t)$ in Figure~\ref{fig:method} predicts reliability credit $G_t^F$. Subtracting this prediction from $G_t^F$ measures how much credit a sampled edit receives above the prediction for that state. This difference, centered and scaled within the batch, supplies the reliability advantage for PPO.

Structural credit updates only the EXTEND/SPLIT choice in the mode head and the EXTEND degree heads, with gradients stopped at the shared graph features. Reliability credit trains the graph encoder and all policy heads, including SPLIT-parent and column-position selection. The value loss also updates the graph encoder. Thus cost feedback targets connectivity decisions, while reliability feedback guides the complete construction policy. Adam optimizes the clipped PPO objectives and smooth-L1 value loss along these gradient paths (Appendix~\ref{app:gradients}). Discrete edits, lifting, and decoding remain outside the differentiable computation.

After training, the construction policy generates candidate code families offline. Independent validation selects the parity-check matrices for final performance testing.

\begin{figure*}[!t]
 \centering\includegraphics[width=.64\textwidth]{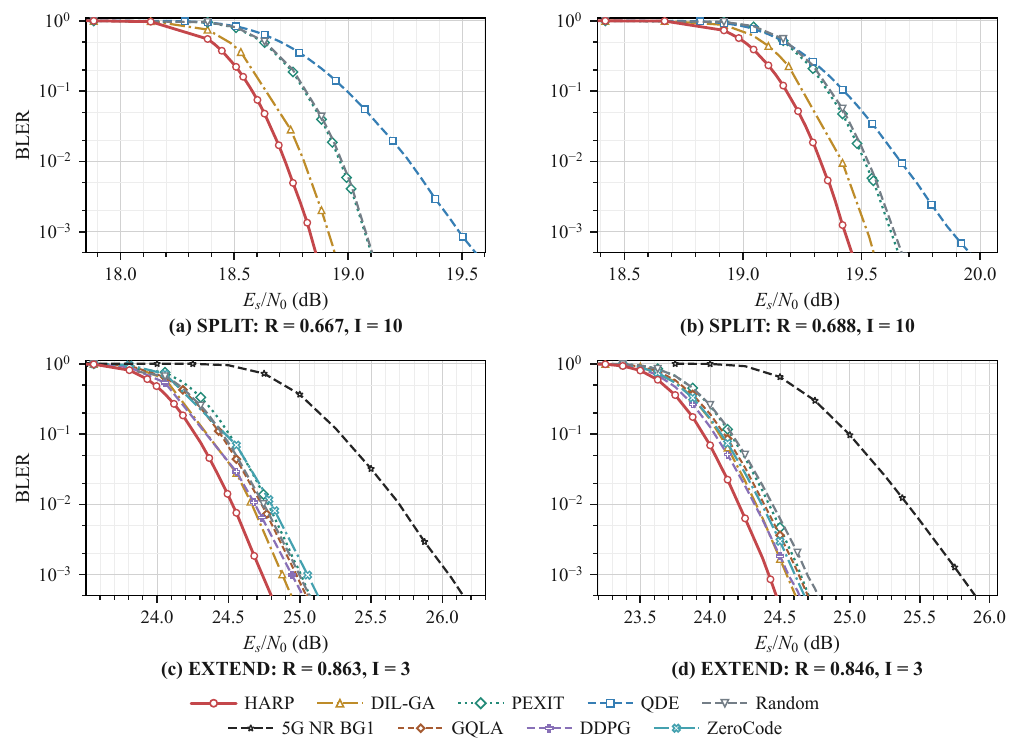}
 \caption{Finite-iteration decoding performance. (a,b) SPLIT at $R=0.667$ and $R=0.688$ with $I=10$. (c,d) EXTEND at $R=0.863$ and $R=0.846$ with $I=3$, including 5G NR base graph 1 (BG1). All methods use the same channel and decoder settings.}
 \label{fig:bler}
\end{figure*}

\section{Experiments}
\subsection{Evaluation Setup}\label{sec:eval-setup}
We test whether one compatible family can achieve reliable decoding across rates with low decoding cost, using baseline comparisons and mechanism ablations. SPLIT and EXTEND start from different fixed cores and are trained separately, testing the framework under different core and construction-rule configurations. Both use a $4\times48$ core and a $22\times66$ final base graph. This sets $T=66-48=22-4=18$ with nominal endpoint rate $R_T=0.667$. Displayed code rates are rounded to three decimal places. The seven training prefixes $\mathcal S=\{2,3,6,9,12,16,18\}$ cover six target rates for 256-level quadrature amplitude modulation (256-QAM) \citep{ran1272026summary} and that endpoint (Appendix~\ref{app:implementation}). Each code carries $8{,}424$ payload bits and a $24$-bit CRC, with blocklength $(48+s)Z$ at prefix $s$ and $Z=192$. We transmit $256$-QAM symbols over an additive white Gaussian noise channel and use layered normalized min-sum decoding \citep{hocevar2004layered,chen2005minsum}, with coefficient $0.75$ and $3/5/7/10$ iterations. Base-graph layers are processed in reverse order, following the Radio Access Network Working Group 1 (RAN1) evaluation convention \citep{ran1272026summary}. Within each lifted layer, we process rows in ascending order. The plotted SNR $E_s/N_0$ is symbol energy divided by noise spectral density. We simulate approximately $130{,}000$ frames per base-grid point for $I=3,5,7$ and $1{,}000{,}000$ for $I=10$, allocating additional samples to refinement points.

Both families compare a decoder-in-the-loop genetic algorithm (DIL-GA) \citep{elkelesh2019ga}, protograph EXIT design (PEXIT) \citep{liva2007}, and random construction. SPLIT additionally includes gradient-based optimization of relaxed protographs (denoted QDE) \citep{shutkov2026qde}. EXTEND includes deep deterministic policy gradient (DDPG) \citep{tian2025gnn}, ZeroCode \citep{lee2026zerocode}, gradient quantization learning (GQLA) \citep{dufrene2025gqla}, and standardized 5G NR base graph 1 (BG1) \citep{3gpp38212}. We adapt the released QDE implementation to the SPLIT construction domain. We adapt DDPG, ZeroCode, and GQLA to HARP's $22\times66$ EXTEND template, sharing its fixed core and parity constraints. Appendix~\ref{app:protocol} details these interfaces and BG1 rate matching. Each method selects one code family before final testing, using the common validation score or its native selection rule. We then compare the selected families at the same code rates, SNRs, and decoder iteration limits. Appendix~\ref{app:code-selection} specifies the selection criteria.

\subsection{Learning across the Rate Family}
Figure~\ref{fig:policy-quality} compares the prefix feedback of Section~4.3 with terminal credit, which assigns one family score to all edits. We examine both average reliability and performance at the weakest rate.

Over the last ten policy updates, HARP lowers average BLER across the $28$ rate--iteration conditions by $16.9\%$ relative to terminal credit. The $90$th percentile of the largest BLER across the seven rates falls by $30.9\%$. Figure~\ref{fig:policy-quality}(b) evaluates all seven rates at their prescribed, condition-specific $E_s/N_0$ values. The fraction of cases in which every rate achieves BLER $\leq0.1$ rises from $0.8\%$ to $94.2\%$ for HARP, versus a final $88.5\%$ for terminal credit. After training, we freeze each policy and construct $200$ code families. For each family, independent validation computes the geometric mean of BLER across all conditions and at its worst rate (Appendix~\ref{app:policy-quality}). Both candidate distributions favor HARP over terminal credit, with a clearer separation at the weakest rate (Figure~\ref{fig:family-validation}). The larger separation at the weakest rate matters for family design: a good average alone does not ensure reliable operation at every rate.

\begin{figure*}[!t]
 \centering\includegraphics[width=.60\textwidth]{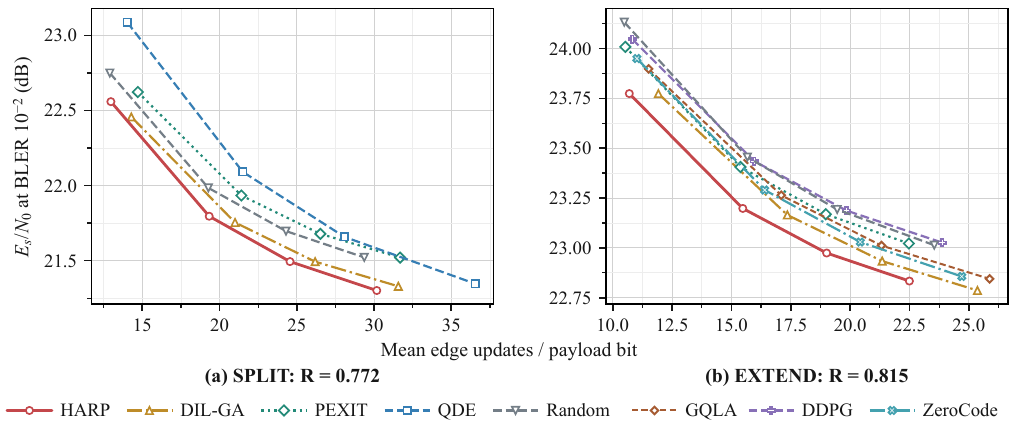}
 \caption{Reliability--complexity trade-offs for (a) SPLIT at $R=0.772$ and (b) EXTEND at $R=0.815$. Each curve uses a fixed code family at iteration limits $3$, $5$, $7$, and $10$. The horizontal and vertical axes show mean edge updates per payload bit and $E_s/N_0$ at BLER $10^{-2}$, respectively. Lower SNR and fewer edge updates indicate better performance.}
 \label{fig:work}
\end{figure*}
\begin{figure*}[!t]
 \centering\includegraphics[width=.64\textwidth]{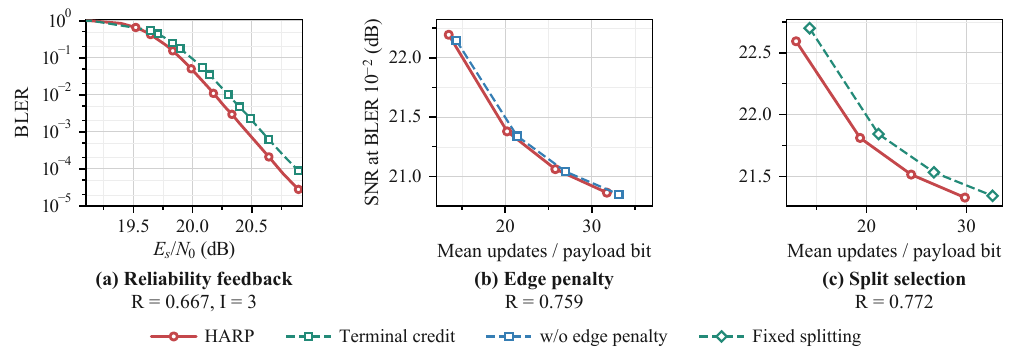}
 \caption{Mechanism ablations. (a) Reliability feedback at $R=0.667$ and $I=3$. (b) Code construction with and without the edge penalty at $R=0.759$. (c) Learned versus fixed splitting at $R=0.772$. Work panels connect the four measured iteration settings. Each study uses its own matched reference.}
 \label{fig:ablation}
\end{figure*}
\subsection{Decoding Performance at Limited Iterations}
In Figure~\ref{fig:bler}(a,b), HARP requires approximately $0.1$ dB less SNR than DIL-GA, the strongest baseline, to reach BLER $10^{-2}$ at both SPLIT rates. The gains are larger against PEXIT and random construction, and reach $0.54$ and $0.34$ dB against gradient-based QDE at $R=0.667$ and $R=0.688$, respectively. Appendix~\ref{app:results} gives additional rate and iteration comparisons. These gains at different rates support coordinating shared edits across the family under finite decoding budgets.

With extension alone, Figure~\ref{fig:bler}(c,d) compares HARP with RL and gradient-based constructors under the same compatibility constraints. DDPG learns matrix edits, ZeroCode builds a library by adding edges, and GQLA updates binary connections using quantized decoder gradients. HARP instead evaluates each edit through the codes that inherit it, coordinating shared connections across rates. At BLER $10^{-2}$ with three decoding iterations, HARP requires $0.136$ and $0.114$ dB less SNR than the strongest baseline at $R=0.863$ and $R=0.846$, respectively. These comparisons include 5G NR BG1 and show clear improvements over the RL-based constructors DDPG and ZeroCode.

\subsection{The Performance--Complexity Trade-off}
Figure~\ref{fig:work}(a,b) compares HARP and baseline codes under SPLIT ($R=0.772$) and EXTEND ($R=0.815$), with iteration limits $3$, $5$, $7$, and $10$. The horizontal axis measures mean work, including CRC-based early stopping (Appendix~\ref{app:mean-work}). Within the shared work range, HARP reaches BLER $10^{-2}$ at a lower SNR threshold than the baselines for the same mean decoding work. These trade-offs reflect two complementary design choices: finite-iteration feedback favors effective connections, while the edge penalty limits their structural cost. Code families constructed from five different core matrices retain this advantage on average (Figure~\ref{fig:extend-work-coverage-mean}), supporting the robustness of HARP's construction strategy to changes in core structure.

\subsection{Ablations and Matrix-Evaluation Budgets}
Figure~\ref{fig:ablation}(a) complements the learning results in Section~5.2: prefix feedback also improves the decoding performance of the selected codes. Figures~\ref{fig:ablation}(b,c) examine structural decisions. At $R=0.759$, the edge penalty reduces mean updates at all four iteration limits while preserving similar SNR thresholds. Learned splitting also requires fewer updates and lower SNR than fixed splitting at each iteration limit. Adapting split locations and their order thus improves reliability and decoding cost together. Appendix~\ref{app:ablation} extends these comparisons to additional rates and iteration limits.

Appendix~\ref{app:completed-credit-budget} examines final selection from families generated after training. Selecting from the first $32$ families yields a design meeting the independent-test target at every rate in two of three HARP runs, versus none for policies trained with equal prefix weights ($\alpha=1$). This supports distance weighting during training to learn policies that produce more reliable candidates for final selection.

Table~\ref{tab:search-budget} relates these gains to construction effort. HARP evaluates $6{,}120$ matrices in either mode, matching DIL-GA and using no more than random search or classical PEXIT construction. Among gradient-based methods, GQLA uses a similar budget, whereas QDE evaluates $72.4$ times as many matrices during extended optimization of its relaxed solution before binary conversion. DDPG and ZeroCode evaluate $3.7$ and $119.3$ times as many matrices as HARP, respectively, with training rewards largely stabilizing in the later stages. HARP thus improves reliability and decoding cost in both SPLIT and EXTEND with comparable or smaller matrix budgets. Notably, HARP evaluates far fewer matrices during construction than the RL-based baselines in EXTEND.

\begin{table}[!htbp]
\centering
\caption{Search/training matrix budgets.}
\label{tab:search-budget}
\small
\setlength{\tabcolsep}{5pt}
\begin{tabular}{lrr}
\toprule
Method & SPLIT & EXTEND \\
\midrule
\HARP{} & $6{,}120$ & $6{,}120$ \\
Random & $5\times3{,}240$ & $6{,}120$ \\
PEXIT & $5\times3{,}240$ & $6{,}120$ \\
DIL-GA & $6{,}120$ & $6{,}120$ \\
QDE & $443{,}089$ & --- \\
GQLA & --- & $6{,}109$ \\
DDPG & --- & $22{,}729$ \\
ZeroCode & --- & $729{,}887$ \\
\bottomrule
\end{tabular}
\par\vspace{2pt}\begin{minipage}{\columnwidth}\footnotesize A dash indicates a method not used in that mode. In SPLIT, $5\times3{,}240$ denotes five independent runs of $3{,}240$ matrices.\end{minipage}
\end{table}

\section{Conclusion}
HARP uses reinforcement learning to solve rate-compatible LDPC family design as a constrained multi-objective graph construction problem. A hierarchical masked policy selects compatible edits, prefix feedback distributes mean and worst-case reliability contributions along shared construction histories, and structural feedback controls edge costs. Experiments under SPLIT and EXTEND show improved finite-iteration decoding and favorable reliability--complexity trade-offs. Ablations and candidate evaluations support these mechanisms for constructing reliable code families with limited decoding work. Future work will explore policy transfer across cores and joint design of graphs and lifting shifts.

\FloatBarrier
\clearpage
\section*{AI Disclosure Statement}
Artificial intelligence (AI) tools, specifically large language models, assisted with literature searches, code implementation and debugging, analysis of simulation outputs, and manuscript writing and formatting. The authors verified the outputs and retain responsibility for the methods, analyses, and conclusions.
\section*{Impact Statement}
This work studies offline construction of error-correcting codes for reliable communication. Better reliability--work trade-offs may reduce iterative decoding costs. Deployment requires validation for the intended channel and decoder. We do not identify additional societal impacts requiring separate emphasis here.
\begingroup
\raggedbottom
\bibliography{references}

@inproceedings{lee2024greedy,
  title = {Training Greedy Policy for Proposal Batch Selection in Expensive Multi-Objective Combinatorial Optimization},
  author = {Lee, Deokjae and Song, Hyun Oh and Cho, Kyunghyun},
  booktitle = {Proceedings of the 41st International Conference on Machine Learning},
  series = {Proceedings of Machine Learning Research},
  volume = {235},
  pages = {26948--26975},
  year = {2024},
  url = {https://proceedings.mlr.press/v235/lee24w.html},
  publisher = {PMLR}
}

@inproceedings{singh2026divide,
  title = {Divide and Learn: Multi-Objective Combinatorial Optimization at Scale},
  author = {Singh, Esha and Wu, Dongxia and Yang, Chien-Yi and Rosing, Tajana and Yu, Rose and Ma, Yian},
  booktitle = {Proceedings of the 43rd International Conference on Machine Learning},
  series = {Proceedings of Machine Learning Research},
  volume = {306},
  pages = {113576--113675},
  year = {2026},
  url = {https://proceedings.mlr.press/v306/singh26h.html},
  publisher = {PMLR}
}

@inproceedings{goudet2026order,
  title = {Black-Box Combinatorial Optimization with Order-Invariant Reinforcement Learning},
  author = {Goudet, Olivier and Suire, Quentin and Go{\"e}ffon, Adrien and Saubion, Fr{\'e}d{\'e}ric and Lamprier, Sylvain},
  booktitle = {Proceedings of the 43rd International Conference on Machine Learning},
  series = {Proceedings of Machine Learning Research},
  volume = {306},
  pages = {36455--36503},
  year = {2026},
  url = {https://proceedings.mlr.press/v306/goudet26a.html},
  publisher = {PMLR}
}

@inproceedings{kool2019attention,
  title = {Attention, Learn to Solve Routing Problems!},
  author = {Kool, Wouter and van Hoof, Herke and Welling, Max},
  booktitle = {International Conference on Learning Representations},
  year = {2019},
  url = {https://openreview.net/forum?id=ByxBFsRqYm}
}

@article{tian2025gnn,
  title = {{GNN}-Based Auto-Encoder for Short Linear Block Codes: A {DRL} Approach},
  author = {Tian, Kou and Yue, Chentao and She, Changyang and Vucetic, Branka and Li, Yonghui},
  journal = {IEEE Transactions on Communications},
  year = {2025},
  doi = {10.1109/TCOMM.2025.3565602},
  volume = {73},
  number = {10},
  pages = {8558--8573}
}

@article{lee2026zerocode,
  title = {{ZeroCode}: On-demand Error-Correcting Code Construction from the Zero Matrix via Reinforcement Learning},
  author = {Lee, Ju-Hyeong and Kim, Yongjune and Kim, Sang-Hyo and Yun, Dae-Young and Kwak, Hee-Youl},
  journal = {arXiv preprint arXiv:2609.34265v1},
  year = {2026},
  url = {https://arxiv.org/abs/2609.34265v1},
  doi = {10.48550/arXiv.2609.34265}
}

@article{shutkov2026qde,
  title = {Learning {LDPC} codes with density evolution over relaxed protographs},
  author = {Shutkov, Gennady and Artemasov, Dmitry and Frolov, Alexey and Rybin, Pavel and Andreev, Kirill},
  journal = {arXiv preprint arXiv:2607.08484},
  year = {2026},
  note = {Version 2},
  url = {https://arxiv.org/abs/2607.08484v2},
  doi = {10.48550/arXiv.2607.08484}
}

@article{elkelesh2019ga,
  title = {Decoder-in-the-Loop: Genetic Optimization-Based {LDPC} Code Design},
  author = {Elkelesh, Ahmed and Ebada, Moustafa and Cammerer, Sebastian and Schmalen, Laurent and ten Brink, Stephan},
  journal = {IEEE Access},
  year = {2019},
  doi = {10.1109/ACCESS.2019.2942999},
  volume = {7},
  pages = {141161--141170}
}

@inproceedings{huang2020mask,
  title = {A Closer Look at Invalid Action Masking in Policy Gradient Algorithms},
  author = {Huang, Shengyi and Onta{\~n}{\'o}n, Santiago},
  year = {2022},
  volume = {35},
  doi = {10.32473/flairs.v35i.130584},
  booktitle = {The International FLAIRS Conference Proceedings}
}

@article{schulman2017ppo,
  title = {Proximal Policy Optimization Algorithms},
  author = {Schulman, John and Wolski, Filip and Dhariwal, Prafulla and Radford, Alec and Klimov, Oleg},
  journal = {arXiv preprint arXiv:1707.06347},
  year = {2017},
  url = {https://arxiv.org/abs/1707.06347},
  doi = {10.48550/arXiv.1707.06347}
}

@article{nguyen2012rate,
  title = {The Design of Rate-Compatible Protograph {LDPC} Codes},
  author = {Nguyen, Thuy Van and Nosratinia, Aria and Divsalar, Dariush},
  journal = {IEEE Transactions on Communications},
  volume = {60},
  number = {10},
  year = {2012},
  doi = {10.1109/TCOMM.2012.081012.110010},
  pages = {2841--2850}
}

@inproceedings{pan2025preference,
  title = {Preference Optimization for Combinatorial Optimization Problems},
  author = {Pan, Mingjun and Lin, Guanquan and Luo, You-Wei and Zhu, Bin and Dai, Zhien and Sun, Lijun and Yuan, Chun},
  booktitle = {Proceedings of the 42nd International Conference on Machine Learning},
  series = {Proceedings of Machine Learning Research},
  volume = {267},
  pages = {47672--47696},
  year = {2025},
  url = {https://proceedings.mlr.press/v267/pan25e.html},
  publisher = {PMLR}
}

@inproceedings{butbaia2026hierarchical,
  title = {Hierarchical Reinforcement Learning for Sparse-Reward Search in Commutative Algebra},
  author = {Butbaia, Giorgi and Orland, Paul and Huang, Coco and Passaro, Davide and Fagan, Lucas and Tarquini, Michele and Dao, Hailong and Eisenbud, David and Shehper, Ali and Gukov, Sergei},
  booktitle = {Proceedings of the 43rd International Conference on Machine Learning},
  volume = {306},
  pages = {10320--10340},
  year = {2026},
  publisher = {PMLR},
  url = {https://proceedings.mlr.press/v306/butbaia26a.html},
  series = {Proceedings of Machine Learning Research}
}

@article{gallager1962,
  author = {Gallager, Robert G.},
  title = {Low-Density Parity-Check Codes},
  journal = {IRE Transactions on Information Theory},
  year = {1962},
  volume = {8},
  number = {1},
  pages = {21--28},
  doi = {10.1109/TIT.1962.1057683}
}

@article{richardson2001,
  author = {Richardson, Thomas J. and Shokrollahi, M. Amin and Urbanke, R{\"u}diger L.},
  title = {Design of Capacity-Approaching Irregular Low-Density Parity-Check Codes},
  journal = {IEEE Transactions on Information Theory},
  year = {2001},
  volume = {47},
  number = {2},
  pages = {619--637},
  doi = {10.1109/18.910578}
}

@article{richardson2018,
  author = {Richardson, Tom and Kudekar, Shrinivas},
  title = {Design of Low-Density Parity Check Codes for {5G} {New Radio}},
  journal = {IEEE Communications Magazine},
  year = {2018},
  volume = {56},
  number = {3},
  pages = {28--34},
  doi = {10.1109/MCOM.2018.1700839}
}

@inproceedings{liva2007,
  author = {Liva, Gianluigi and Chiani, Marco},
  title = {Protograph {LDPC} Codes Design Based on {EXIT} Analysis},
  booktitle = {IEEE Global Telecommunications Conference},
  year = {2007},
  pages = {3250--3254},
  doi = {10.1109/GLOCOM.2007.616}
}

@article{hu2005,
  author = {Hu, Xiao-Yu and Eleftheriou, Evangelos and Arnold, Dieter M.},
  title = {Regular and Irregular Progressive Edge-Growth {Tanner} Graphs},
  journal = {IEEE Transactions on Information Theory},
  year = {2005},
  volume = {51},
  number = {1},
  pages = {386--398},
  doi = {10.1109/TIT.2004.839541}
}

@article{huang2020coding,
  author = {Huang, Lingchen and Zhang, Huazi and Li, Rong and Ge, Yiqun and Wang, Jun},
  title = {{AI} Coding: Learning to Construct Error Correction Codes},
  journal = {IEEE Transactions on Communications},
  year = {2020},
  volume = {68},
  number = {1},
  pages = {26--39},
  doi = {10.1109/TCOMM.2019.2951403}
}

@inproceedings{choukroun2024linear,
  author = {Choukroun, Yoni and Wolf, Lior},
  title = {Learning Linear Block Error Correction Codes},
  booktitle = {Proceedings of the 41st International Conference on Machine Learning},
  year = {2024},
  volume = {235},
  pages = {8801--8814},
  publisher = {PMLR},
  series = {Proceedings of Machine Learning Research},
  url = {https://proceedings.mlr.press/v235/choukroun24a.html}
}

@inproceedings{choukroun2024foundation,
  author = {Choukroun, Yoni and Wolf, Lior},
  title = {A Foundation Model for Error Correction Codes},
  booktitle = {International Conference on Learning Representations},
  year = {2024},
  url = {https://openreview.net/forum?id=7KDuQPrAF3}
}

@article{choukroun2024factor,
  author = {Choukroun, Yoni and Wolf, Lior},
  title = {Factor Graph Optimization of Error-Correcting Codes for Belief Propagation Decoding},
  journal = {arXiv preprint arXiv:2406.12900},
  year = {2024},
  note = {Version 2},
  url = {https://arxiv.org/abs/2406.12900v2},
  doi = {10.48550/arXiv.2406.12900}
}

@inproceedings{chen2005minsum,
  title = {Improved Min-Sum Decoding Algorithms for Irregular {LDPC} Codes},
  author = {Chen, Jinghu and Tanner, R. M. and Jones, C. and Li, Yan},
  booktitle = {IEEE International Symposium on Information Theory},
  year = {2005},
  pages = {449--453},
  doi = {10.1109/ISIT.2005.1523374}
}

@inproceedings{hocevar2004layered,
  title = {A Reduced Complexity Decoder Architecture via Layered Decoding of {LDPC} Codes},
  author = {Hocevar, D. E.},
  booktitle = {IEEE Workshop on Signal Processing Systems},
  year = {2004},
  pages = {107--112},
  doi = {10.1109/SIPS.2004.1363033}
}

@techreport{3gpp38212,
  author = {{3GPP}},
  title = {{5G; NR; Multiplexing and channel coding}},
  institution = {ETSI},
  number = {TS 138 212 V19.4.0},
  year = {2026},
  url = {https://www.etsi.org/deliver/etsi_ts/138200_138299/138212/19.04.00_60/ts_138212v190400p.pdf},
  type = {Technical specification},
  month = {July}
}

@manual{ieee80211,
  author = {{IEEE}},
  title = {{IEEE} Standard for Information Technology---Telecommunications and Information Exchange between Systems Local and Metropolitan Area Networks---Specific Requirements Part 11: Wireless {LAN} Medium Access Control ({MAC}) and Physical Layer ({PHY}) Specifications},
  organization = {IEEE},
  edition = {IEEE Std 802.11-2024},
  year = {2025},
  doi = {10.1109/IEEESTD.2025.10979691},
  url = {https://ieeexplore.ieee.org/document/10979691/}
}

@article{dufrene2025gqla,
 author = {Dufr{\`e}ne, Louis-Adrien and Lampin, Quentin and Larue, Guillaume},
 title = {Learning Linear Block Codes With Gradient Quantization},
 journal = {IEEE Transactions on Communications},
 volume = {73}, number = {12}, pages = {13103--13116}, year = {2025},
 doi = {10.1109/TCOMM.2025.3615681}
}

@article{cheng2025rate,
 author = {Cheng, Yukun and Chen, Wei and Hou, Tianwei and Li, Geoffrey Ye and Ai, Bo},
 title = {Learning Rate-Compatible Linear Block Codes: An Auto-Encoder Based Approach},
 journal = {IEEE Transactions on Vehicular Technology},
 volume = {74}, number = {4}, pages = {6745--6749}, year = {2025},
 doi = {10.1109/TVT.2024.3511697}
}

@techreport{ran1272026summary,
  author = {{3GPP}},
  title = {{FL} Summary \#5 for {6G} Channel Coding},
  institution = {TSG RAN WG1},
  number = {R1-2610590},
  year = {2026},
  note = {Meeting 127, Calgary, Canada, November 16--20, 2026. Prepared by the moderator (ZTE); archived revision v041},
  url = {https://www.3gpp.org/ftp/tsg_ran/WG1_RL1/TSGR1_127/Docs/R1-2610590.zip}
}
\bibliographystyle{icml2027}
\clearpage
\endgroup
\appendix\onecolumn\raggedbottom

\renewcommand{\arraystretch}{1.10}
\FloatBarrier

\section{Construction of a Rate-Compatible Family}\label{app:implementation}

HARP evaluates several codes produced by one construction sequence. We first specify which prefixes represent the desired rates, then show how the graph edits preserve compatibility and how the policy samples them.

\subsection{Choosing Code Rates Along the Construction Sequence}

Let the initial protograph $B_0$ have $m_0$ check nodes and $n_0$ variable nodes, with $k_0=n_0-m_0$ information variables. Each EXTEND or SPLIT step adds one check node and one variable node. After $s$ steps, the graph $B_s$ therefore has $m_0+s$ rows and $n_0+s$ columns, while $k_0$ remains fixed. Under the no-puncturing and independent-constraint assumptions in Section~3, its nominal rate is $R_s=k_0/(n_0+s)$. For a trajectory of $T$ steps, $R_0=k_0/n_0$ and $R_T=k_0/(n_0+T)$ are the initial and final rates.

For a target rate $R_T\le r<R_0$, we choose the fewest construction steps needed to obtain $R_s\le r$:
\begin{equation}\label{eq:target-rate-step}
s=\left\lceil\frac{k_0}{r}\right\rceil-n_0 .
\end{equation}
The ceiling $\lceil\cdot\rceil$ rounds up to the nearest integer. For $k_0=44$, $n_0=48$ and $T=18$, the six target rates $\{916.5,885,841,797,754,711\}/1024$ for $256$-QAM in the 3GPP evaluation settings \citep{ran1272026summary}, together with $2/3$, select $\mathcal S=\{2,3,6,9,12,16,18\}$. Other target rates within $[R_T,R_0)$ determine $\mathcal S$ by the same rule.

The information length is $k_0Z$, whereas the codeword length at prefix $s$ is $(n_0+s)Z$. With $Z=192$, each code encodes the same $8{,}448$ information bits into a codeword of length $(48+s)Z$, so later prefixes yield longer codewords and lower rates. Changing $Z$ scales the information length and codeword length without enlarging the protograph processed by the policy.

\subsection{Compatibility of EXTEND and SPLIT}

Rate compatibility requires a lower-rate codeword to retain the bits already transmitted at a higher rate. To verify this property, consider a binary parity-check matrix $H$ with $m$ rows and $n$ columns. Let $\boldsymbol x\in\{0,1\}^{1\times n}$ be a codeword satisfying $H\boldsymbol x^\top=0$, and let $p\in\{0,1\}$ be the added parity bit. All additions below are modulo two.

EXTEND leaves the existing equations unchanged and adds $\boldsymbol a^\top\boldsymbol x^\top+p=0$, where $\boldsymbol a\in\{0,1\}^{n\times1}$ specifies the existing bits connected to the new check. Thus the added equation uniquely determines $p=\boldsymbol a^\top\boldsymbol x^\top$ without changing $\boldsymbol x$.

SPLIT replaces one parent check row $\boldsymbol r\in\{0,1\}^{1\times n}$ with two child rows. Partition the parent's nonzero positions into disjoint, nonempty sets $U$ and $V$. Let $\boldsymbol r_U$ and $\boldsymbol r_V$ equal $\boldsymbol r$ on the corresponding sets and zero elsewhere, so $\boldsymbol r=\boldsymbol r_U+\boldsymbol r_V$. The child equations are $\boldsymbol r_U\boldsymbol x^\top+p=0$ and $\boldsymbol r_V\boldsymbol x^\top+p=0$. Their sum recovers the parent equation because the two occurrences of $p$ cancel. Conversely, a codeword satisfying the parent equation has $\boldsymbol r_U\boldsymbol x^\top=\boldsymbol r_V\boldsymbol x^\top$, so both children determine the same unique $p$. Both operations therefore extend each existing codeword while preserving its original bits (Figure~\ref{fig:family}).

The lifted family follows the same construction sequence. We assign compatible cyclic shifts to the completed graph and record each EXTEND step, each SPLIT parent, and the assignment of its connections to the two children. To obtain the lifted matrix $H_s$ for step $s$, we undo later steps in reverse order. Undoing SPLIT combines the child constraints to recover the parent and eliminates their shared added parity variables. Undoing EXTEND removes the added check constraints and parity variables. This procedure recovers the code at each step in $\mathcal S$ for evaluation and feedback.

\subsection{Sampling Graph Edits with the Construction Policy}

At construction step $t$, the graph encoder maps state $S_t$ to column embeddings $\{h_j\}$ and graph summary $z_t$, using node types and degrees, edge types, and graph statistics. The mode head samples $u_t$, either EXTEND or a legal SPLIT parent. The edit-context module combines this choice with $z_t$ and, for SPLIT, the parent embedding to produce $c_t$. The degree heads choose how many connections to select in each column group, giving $\boldsymbol d_t$. The position head then selects their column indices $\boldsymbol p_t$ under the legal masks. Table~\ref{tab:action-interfaces} uses the same notation as Section~4.2 and Figure~\ref{fig:method}. This sampling procedure is used both to collect training trajectories and to generate candidate families after training.

\begin{table}[htbp]
\centering
\caption{Network components and their inputs and outputs.}
\label{tab:action-interfaces}
\small\setlength{\tabcolsep}{4pt}
\begin{tabularx}{\linewidth}{@{}p{.22\linewidth}p{.32\linewidth}X@{}}
\toprule
Component & Input & Output / role\\
\midrule
Graph encoder & State $S_t$ & Node embeddings, including $\{h_j\}$, and graph summary $z_t$\\
Mode head & Graph summary $z_t$ & Distribution over modes, sampled mode $u_t$\\
Edit-context module & $z_t$, embedding of $u_t$, parent embedding for SPLIT & Edit context $c_t$\\
Degree heads & $c_t$ and legal degree masks & $\boldsymbol d_t$: selected connection counts for core and prior parity columns\\
Position head & $c_t$, $\{h_j\}$, $\boldsymbol d_t$ and legal masks & $\boldsymbol p_t$: selected column indices, sampled autoregressively using a GRU\\
Value head & Graph summary $z_t$ & $V(S_t)$: predicted reliability credit\\
\bottomrule
\end{tabularx}
\end{table}

\begin{figure}[!htb]
\begin{minipage}[t]{.50\linewidth}
\vspace{0pt}
The position head uses a GRU to condition each column choice on earlier choices within the same edit. For column embedding $h_j$ and edit context $c_t$, learned projections give the key $k_j=W_Kh_j+b_K$ and initial query $q_1=W_Qc_t+b_Q$. Here $W_K,W_Q$ are trainable weight matrices and $b_K,b_Q$ are bias vectors. At draw $k$, a trainable vector $v$ gives the score $\eta_{k,j}=v^\top\tanh(k_j+q_k)$, where $\tanh$ acts elementwise. Equation~\ref{eq:position-sampling} converts these scores into probabilities $p_k(j)$ over the remaining legal columns $\mathcal A_k$. After sampling $j_k$, the GRU updates $q_k$ using $h_{j_k}$, and the mask removes $j_k$ from $\mathcal A_k$. Figure~\ref{fig:pointer} illustrates three draws. Reusing the column keys avoids re-encoding the graph after each draw, while the query update lets later connections depend on earlier selections.
\end{minipage}\hfill
\begin{minipage}[t]{.47\linewidth}
\vspace{0pt}
\centering
\includegraphics[width=\linewidth]{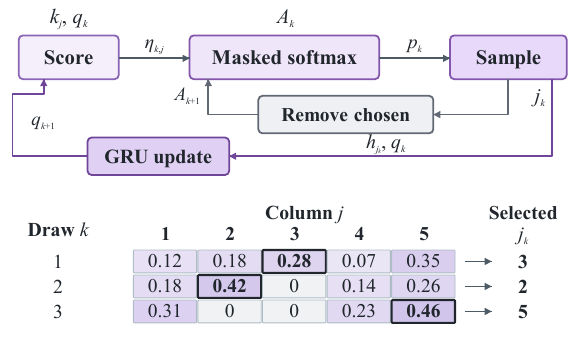}
\caption{Autoregressive column selection within one edit. Table columns identify candidate columns $j$, and rows identify draws $k$. Entries are illustrative probabilities $p_k(j)$. Outlines mark sampled columns $j_k$, which are excluded from later draws. Gray cells have probability zero.}\label{fig:pointer}
\end{minipage}
\end{figure}

\FloatBarrier

\section{Reliability and Structural Feedback}\label{app:credit}

\subsection{Score Decomposition and Construction-history Credit}

The score $J_F$ in Equation~\ref{eq:family} balances the mean relative reliability gain and its smallest value across operating conditions. To retain the origin of each measurement, let $\mathcal C_s$ collect the conditions evaluated at prefix $s\in\mathcal S$. These sets partition the full set $\mathcal C$. Let $m=\min_{c\in\mathcal C}g_c$ be the smallest gain, $n_s^{\min}$ the number of conditions in $\mathcal C_s$ attaining it, and $n^{\min}=\sum_{s\in\mathcal S}n_s^{\min}$ the total number of ties. The contribution $F_s$ of prefix $s$ consists of its share of the mean and its share of this minimum:
\begin{equation}
F_s=\underbrace{\frac{1}{2|\mathcal C|}\sum_{c\in\mathcal C_s}g_c}_{\text{prefix share of the mean}}+
\underbrace{\frac{n_s^{\min}}{2n^{\min}}m}_{\text{share of the family minimum}} .
\label{eq:prefix-decomposition}
\end{equation}
Every gain belongs to exactly one set $\mathcal C_s$, and $n^{\min}\ge1$. Summing the first term therefore counts each gain once, while the weights on $m/2$ sum to one even when the minimum is tied. Hence the contributions recover the original family score exactly:
\begin{equation}
\sum_{s\in\mathcal S}F_s=
\frac{1}{2|\mathcal C|}\sum_{c\in\mathcal C}g_c+
\frac{m}{2}\frac{\sum_s n_s^{\min}}{n^{\min}}=J_F .
\label{eq:prefix-conservation}
\end{equation}
This identity decomposes the observed family score exactly. The mean term of $F_s$ uses measurements from prefix $s$, whereas its minimum term depends on the complete family. Later actions can change which operating point attains the minimum and hence the contribution assigned to an earlier prefix, even when that prefix's measured performance is unchanged.

\paragraph{Assignment through the construction history.}
The prefix graph $B_s$ is formed by edits $a_1,\ldots,a_s$. HARP uses this structural history to select which actions receive $F_s$, assigning it to actions $t\le s$ with weight $\alpha^{s-t}$. This weight decreases with the number of intervening edits. For the evaluated prefix set $\mathcal S=\{2,3,6,9,12,16,18\}$, the credit assigned to action $5$ is
\begin{equation}
G_5^F=\alpha F_6+\alpha^4F_9+\alpha^7F_{12}
       +\alpha^{11}F_{16}+\alpha^{13}F_{18}.
\label{eq:credit-action-five}
\end{equation}
Prefixes $2$ and $3$ precede this action and contribute no term. Later prefixes contain the action together with additional edits. Choosing $0<\alpha<1$ emphasizes nearer prefixes, which contain fewer subsequent edits. We use $\alpha=0.8$ in HARP. The rule thus uses the construction sequence to make a shared family score more specific to each decision. Setting $\alpha=1$ keeps the assignment to earlier actions but removes distance decay, isolating the effect of distance weighting (Appendix~\ref{app:completed-credit-budget}).

\paragraph{From a family score to action feedback.}
Equation~\ref{eq:prefix-conservation} establishes an exact score decomposition. Equation~\ref{eq:credit} defines a construction-history credit rule for policy learning: structural inclusion determines which actions receive each contribution, and distance weights set their relative emphasis. These choices define the policy's learning signal. Equivalence between the resulting updates and optimization of $J_F$ does not follow from the decomposition identity. Terminal credit instead assigns $J_F$ to every action. Section~5.2 and Appendix~\ref{app:policy-quality} compare these allocations through training performance and the quality of newly generated families.

\subsection{Assigning Edge-cost Feedback to Decisions}

Section~4.4 defines the penalty $\varphi_s\le0$ for edges exceeding the reference count in the graph at step $s$. The family structural score $J_C$ combines these penalties to account for both the average edge cost and the largest penalty across the family:
\begin{equation}
J_C=\frac{1}{2|\mathcal S|}\sum_{s\in\mathcal S}\varphi_s+\frac12\min_{s\in\mathcal S}\varphi_s .
\end{equation}
Here $|\mathcal S|$ is the number of codes in the evaluated family. A larger $J_C$ means a smaller edge penalty.

HARP assigns structural feedback by comparing $J_C$ under alternative legal edits. For mode choices, it uses two comparisons. The first replaces an EXTEND choice with a legal SPLIT choice, or vice versa. The second exchanges the construction steps of an EXTEND and a SPLIT, changing which prefixes include their added edges. For each comparison, HARP computes the resulting prefix edge counts, converts them to penalties $\varphi_s$, and recomputes $J_C$. The score difference measures the edge-cost advantage of the sampled choice. If an affected prefix has a reliability loss beyond the tolerance relative to the reference BLER, HARP reduces the magnitude of this feedback. This weakens the incentive to save edges by changing the edit type or its position in the construction sequence while reliability is poor, including early in training.

For an EXTEND degree choice, HARP subtracts that edit's selected connections from the affected prefix edge counts and recomputes $J_C$. The difference measures their added penalty against the same preceding graph, rather than charging the decision for the entire accumulated edge cost. This degree penalty remains active when feedback for edit type and position in the construction sequence is reduced. It therefore discourages improving reliability simply by adding more connections. All comparisons use recorded counts and decoding results, requiring no additional decoding.

\subsection{Policy and Value Updates}
\label{app:gradients}

The two feedback signals update different parts of the policy (Table~\ref{tab:gradient-routes}). Structural feedback updates the probability of choosing EXTEND rather than SPLIT and the degree heads used for EXTEND. The probability of SPLIT is the sum of the probabilities assigned to all legal parents. Structural gradients stop at the shared graph features, so they do not update the encoder. Reliability feedback updates the encoder and all action heads, including SPLIT-parent and connection-position selection.

\begin{table}[htbp]
\centering
\caption{Direct parameter-update routes. Structural gradients use detached shared features.}
\label{tab:gradient-routes}
\small
\begin{tabular}{@{}p{.38\linewidth}p{.16\linewidth}p{.16\linewidth}p{.18\linewidth}@{}}
\toprule
Parameter group & Reliability & Value loss & Structural cost\\
\midrule
Graph encoder & Yes & Yes & No\\
Mode head & Yes & No & Yes\\
Edit-context module & Yes & No & No\\
Degree heads & Yes & No & EXTEND only\\
Position head & Yes & No & No\\
Value head & No & Yes & No\\
\bottomrule
\end{tabular}
\end{table}

The value head predicts the expected reliability feedback at the current construction state. Its target is $G_t^F$ for prefix credit and $J_F$ for terminal credit. Subtracting this prediction from the observed feedback gives the reliability advantage: a positive value means the sampled decision received more feedback than predicted. We center and scale these differences within the batch before the policy update. Structural advantages use the corresponding edge-score differences. A smooth-L1 regression loss trains the value head and graph encoder against the reliability targets.

We use the PPO clipped surrogate objective \citep{schulman2017ppo}. Let $\kappa$ index the reliability and structural policy objectives, and let $A_t^\kappa$ be the corresponding normalized advantage. The importance-sampling ratio $\rho_t^\kappa$ is the probability of the sampled decision under the current policy divided by its probability under the behavior policy that collected the batch. With $\E_t$ denoting the empirical batch average and $\clip$ clipping this ratio to $[0.8,1.2]$, the objective is
\begin{equation}
L_\kappa=\E_t\!\left[\min\!\left(\rho_t^\kappa A_t^\kappa,\clip(\rho_t^\kappa,0.8,1.2)A_t^\kappa\right)\right].
\end{equation}
The minimum limits the improvement credited to a large change in action probability. Adam optimizes these objectives together with the value loss, following the parameter routes in Table~\ref{tab:gradient-routes} and applying gradient clipping.

\FloatBarrier

\section{Evaluation Protocol and Baseline Adaptation}\label{app:protocol}

\subsection{Channel, Decoder, and Rate-matching Settings}

Table~\ref{tab:setup} summarizes the channel and decoder settings used for all methods. Within each family, HARP and the adapted baselines use the same fixed core and parity constraints. After construction, we keep each code fixed and evaluate it with the same modulation, channel, and layered normalized min-sum (NMS) decoder. The reverse base-layer order follows the RAN1 evaluation convention \citep{ran1272026summary}. Decoding stops when the CRC24B check passes at the end of a full iteration or the iteration limit is reached.

\paragraph{Decoding work.}\label{app:mean-work}
The RAN1 evaluation agreement collected in \citet{ran1272026summary} measures complexity as the iteration count times the number of ones in the lifted parity-check matrix, normalized by code-block size. We average the resulting edge-update counts across decoded frames with early stopping and normalize by the $44Z-24$ payload bits. At prefix $s$, one full layered iteration updates all $ZE_s$ lifted edges. For $N_{\mathrm f}$ decoded frames, let $i_n\leq I$ be the iterations completed for frame $n$. Then $\bar I_s=N_{\mathrm f}^{-1}\sum_n i_n$, and Equation~\ref{eq:mean-work} becomes
\begin{equation}
 C_{\mathrm{mean}}(s,I)=\frac{ZE_s}{44Z-24}\frac{1}{N_{\mathrm f}}\sum_{n=1}^{N_{\mathrm f}}i_n.
\end{equation}
This mean work accounts for both graph density and early stopping, in edge updates per payload bit. Each plotted point evaluates it at the SNR required for the target BLER.

\begin{table}[htbp]
\caption{Link settings for the two constructed families. The standardized BG1 reference uses its own lifting and rate matching.}
\label{tab:setup}
\centering
\small
\setlength{\tabcolsep}{3pt}
\begin{tabular}{@{}lr@{\hspace{2em}}lr@{}}\toprule
Setting & Value & Setting & Value\\\midrule
Core size & $4\times48$ & Decoder & Layered NMS\\
Lifting factor & $Z=192$ & Normalization & $0.75$\\
Payload / CRC & 8424 bits / CRC24B & Iteration budgets & $3,5,7,10$\\
Modulation & 256-QAM & Training prefixes & $2,3,6,9,12,16,18$\\\bottomrule\end{tabular}
\end{table}

The 5G NR BG1 reference in Figures~\ref{fig:bler}(c,d) and~\ref{fig:extend-iteration-coverage} uses lifting factor $Z=384$ from lifting set $1$. It uses redundancy version zero (RV0), the rate-matching setting for the initial transmission. Its payload length and transmitted blocklength match those of EXTEND at each plotted rate. All codes use the same $256$-QAM additive white Gaussian noise (AWGN) channel, NMS coefficient $0.75$, and iteration limits.

\subsection{Constructor Interfaces}\label{app:constructor-interfaces}

Table~\ref{tab:formulations} compares the representations, decisions, and feedback used by the RL constructors. We adapt the code-design stage of the GNN-DRL auto-encoder \citep{tian2025gnn} to the common $22\times66$ EXTEND template, retaining its released graph network, DDPG algorithm, and training reward. We similarly retain ZeroCode's actor--critic architecture, PPO settings, and training reward \citep{lee2026zerocode}. The policy builds candidate matrices by adding legal edges, yielding a code library for final selection. For QDE, we retain the released density-evolution optimizer and adapt the feasible-domain projection and channel inputs to SPLIT and 256-QAM. From 200 feasible binary completions of its final relaxed solution, we select the family with the lowest density-evolution objective. GQLA retains the released quantized-gradient updates under the shared EXTEND constraints \citep{dufrene2025gqla}, including updates to the parity block's strict lower triangle. Its native validation rule retains each run's best epoch. Among run winners admitting the common lifting procedure, we select the lowest-validation-BLER design. All constructed codes are evaluated with the same NMS decoder.

\begin{table}[htbp]
\caption{Representations and learning mechanisms of the three RL constructors. Baseline descriptions refer to their original formulations. Their code-design components are adapted to the common decoder in this study.}
\label{tab:formulations}
\centering\small\setlength{\tabcolsep}{4pt}
\begin{tabularx}{\linewidth}{@{}p{.11\linewidth}p{.23\linewidth}p{.29\linewidth}X@{}}
\toprule
Method & Representation & Construction and RL algorithm & Feedback\\
\midrule
DDPG & Short-code parity-check matrix & Flips selected matrix entries using a DDPG-trained policy & Decoder feedback for the constructed matrix\\
ZeroCode & Code library indexed by edge count & One legal edge addition per step with PPO & Decoding feedback for candidates in the library\\
HARP & Protographs lifted to different blocklengths & Compatible graph edits with PPO, each selecting a mode, degrees and positions & Multi-rate reliability assigned by edit history, edge cost assigned to mode and degree choices\\
\bottomrule
\end{tabularx}
\end{table}

\subsection{Code Selection and Independent Testing}\label{app:code-selection}

The final comparisons use one selected code family per method. For a fair comparison of the candidate families, HARP, random search, PEXIT, DIL-GA, DDPG, and ZeroCode use the common score defined below, balancing decoding reliability against structural cost. QDE and GQLA retain their method-specific density-evolution and training-validation selection criteria, respectively, as described in Appendix~\ref{app:constructor-interfaces}. For methods using the common score, validation covers the seven prefixes and four decoder iteration limits in Section~5.1. Final testing uses independent frames and channel noise, so test results do not influence selection.

Let $j$ index a validation condition and sample group, including its prefix, SNR, and iteration limit. Let $e_j$ denote the candidate CRC frame-error count and $e_j^{\rm ref}$ the fixed reference count, both measured over $N_j$ frames under matched conditions. We use a half-count correction to define the logarithm when no errors are observed. The reliability score is
\begin{equation}
 g_j=20\ln\frac{(e_j^{\rm ref}+1/2)/(N_j+1)}{(e_j+1/2)/(N_j+1)},
 \qquad V_R=\tfrac12\operatorname{mean}_j g_j+\tfrac12\min_j g_j.
 \label{eq:validation-reliability}
\end{equation}
Larger $g_j$ means a larger BLER improvement relative to the fixed reference. The mean measures improvement across validation conditions, while the minimum gives weight to the condition with the smallest improvement.

For prefix $s\in\mathcal S$, let $E_s$ denote the candidate base-graph edge count and $E_s^{\rm ref}$ the fixed reference edge count. We penalize edges exceeding the reference edge count:
\begin{equation}
 c_s=-\max(E_s-E_s^{\rm ref},0),\qquad
 V_C=\tfrac12\operatorname{mean}_{s\in\mathcal S}c_s+\tfrac12\min_{s\in\mathcal S}c_s.
 \label{eq:validation-complexity}
\end{equation}
Here, $c_s$ penalizes excess edges at prefix $s$, while $V_C$ combines the average penalty across prefixes with the largest penalty.
The total selection score combines reliability with the edge penalty:
\begin{equation}
 V=V_R+V_C.
 \label{eq:validation-total}
\end{equation}
Higher scores favor lower validation BLER with fewer additional edges. We then select the candidate family with the highest $V$ for independent testing.

After selection, the graph and lifting shifts remain fixed throughout testing. All methods use the same channel, payload, and NMS decoder settings within each comparison.

\FloatBarrier

\section{Learning and Candidate Quality}\label{app:policy-quality}

\subsection{Reliability Throughout Training}

\begin{figure}[htbp]\centering\includegraphics[width=.98\linewidth]{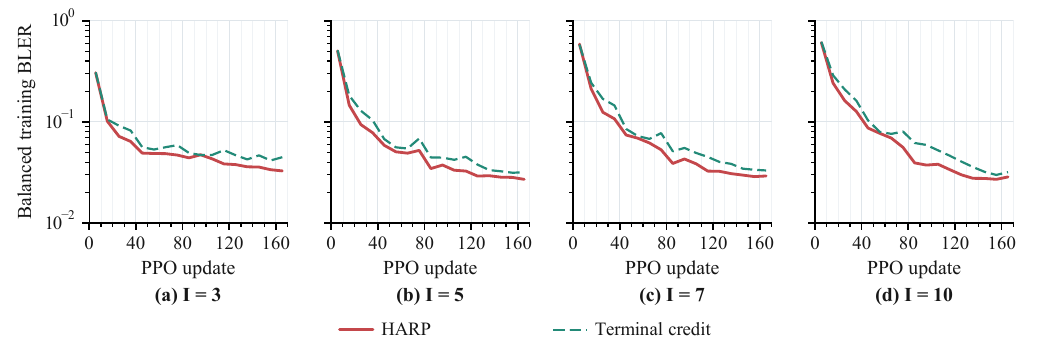}\caption{Training BLER at three, five, seven and ten iterations (left to right). Each point averages seven rates over ten policy updates.}\label{fig:learning-by-I}\end{figure}

Figure~\ref{fig:policy-quality} shows that prefix credit improves reliability across the code family during training. Figure~\ref{fig:learning-by-I} separates this result by iteration limit to determine whether the improvement holds under different decoding budgets.

At three, five, seven, and ten iterations, HARP reaches a lower mean BLER than terminal credit by the end of training. The curves separate as training proceeds, with the largest final gap at three iterations. Thus, the gain in the aggregate result is present at every iteration limit, including the tightest decoding budget. Feedback from each prefix helps the shared policy improve codes that must decode after only a few rounds of message passing.

\subsection{Code Families Generated by the Trained Policy}

We next test whether the trained policy generates better families before selecting a final design. We freeze each policy and evaluate all $200$ new families it generates. Let $\mathcal H$ denote a candidate family and $\mathcal R=\{R_s:s\in\mathcal S\}$ its seven rates. At rate $r$, $q_r(\mathcal H)$ is the geometric mean BLER over four iteration limits and two independent groups of $8192$ frames. A geometric mean averages BLER on a logarithmic scale, giving equal weight to relative differences across these conditions. We use $Q_{\rm geo}$ for the geometric-mean BLER across rates and $Q_{\max}$ for the BLER score at the least reliable rate:

\begin{equation} Q_{\rm geo}(\mathcal H)=\left(\prod_{r\in\mathcal R}q_r(\mathcal H)\right)^{1/7},\qquad Q_{\max}(\mathcal H)=\max_{r\in\mathcal R}q_r(\mathcal H). \label{eq:completed-budget-quality}\end{equation}

\begin{figure}[!htbp]\centering \begin{minipage}[b]{.41\linewidth}\centering\includegraphics[width=\linewidth,height=.185\textheight,keepaspectratio]{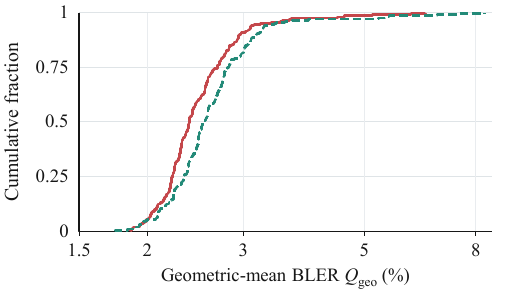}\par\small (a) Overall reliability\end{minipage}\hspace{.04\linewidth} \begin{minipage}[b]{.41\linewidth}\centering\includegraphics[width=\linewidth,height=.185\textheight,keepaspectratio]{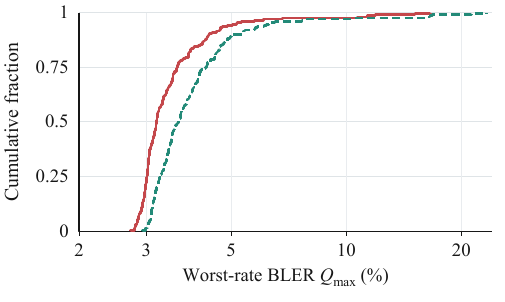}\par\small (b) Weakest-rate reliability\end{minipage}\par\vspace{3pt}{\small\textcolor[HTML]{D64045}{\rule[.5ex]{14pt}{.8pt}} HARP\qquad\textcolor[HTML]{278F84}{\textendash\,\textendash} Terminal credit}\caption{Validation BLER of all 200 code families generated by each policy after training, with its parameters held fixed. Panel (a) shows the geometric-mean score $Q_{\rm geo}$ across seven rates, and panel (b) the weakest-rate score $Q_{\max}$. The vertical axis gives the fraction of candidates at or below each score. Lower $Q_{\rm geo}$ and $Q_{\max}$ indicate lower BLER across rates and at the least reliable rate, respectively. Solid red and dashed teal curves denote prefix and terminal credit, respectively.}\label{fig:family-validation}\label{fig:worst-rate}\end{figure}

Figure~\ref{fig:family-validation} compares the quality of all generated candidates. The horizontal axis is the candidate's BLER score, $Q_{\rm geo}$ in panel (a) and $Q_{\max}$ in panel (b), expressed as a percentage. At any horizontal value, the vertical axis gives the fraction of the $200$ candidates whose score is no larger. Thus a higher curve at a given score means that more candidates satisfy that reliability threshold. HARP reaches the 50\% level at a lower BLER in both panels, with a larger reduction for the weakest-rate score $Q_{\max}$. This agrees with Section~5.2 and shows that prefix credit improves the pool of candidate families before final selection. The next comparison tests whether this quality gain helps find a reliable family from fewer candidates.

\subsection{Finding Reliable Code Families with Fewer Candidates}\label{app:completed-credit-budget}

The candidate distributions above measure code quality before final selection. We next examine whether HARP learns consistently across random seeds and whether its candidates make a reliable final design easier to find. We compare HARP ($\alpha=0.8$), prefix credit without distance decay ($\alpha=1$), terminal credit, and a genetic algorithm (GA) using the same legal SPLIT operations. Each method uses three independent seeds. The learned variants share architecture, structural feedback, and training frame allocation, differing only in reliability credit. GA searches legal construction sequences by selection, crossover, and mutation.

For final selection after training or search, we consider the first $B$ candidate code families, with $B\in\{1,2,4,8,16,32,64,128,200\}$. For this reliability-focused comparison, we select the candidate with the lowest worst-rate BLER score $Q_{\max}$. If candidates tie, we prefer lower average BLER $Q_{\rm geo}$, then fewer edges. We evaluate this candidate again on independent test samples. It succeeds if the geometric-mean BLER at every rate is at most $3\%$, equivalently $Q_{\max}\le0.03$.

\begin{figure}[!htbp]\centering\includegraphics[width=.72\linewidth]{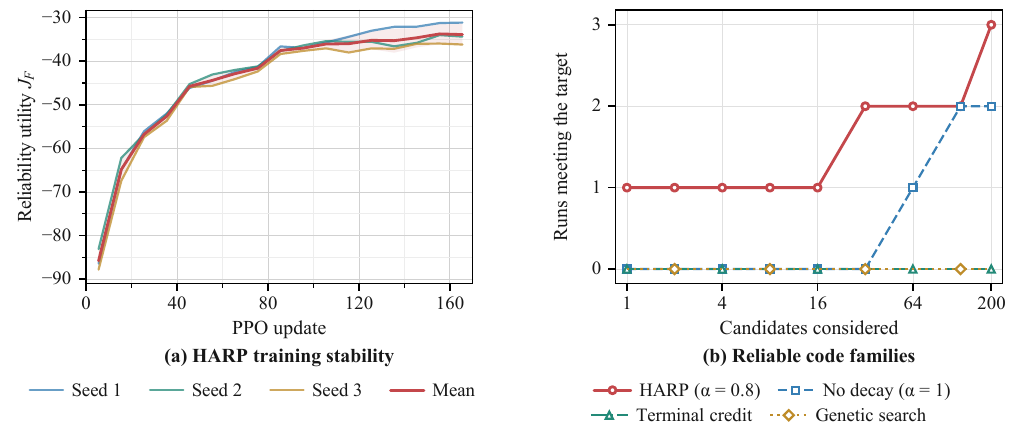}\caption{Training stability and final code-family selection. (a) Reliability score $J_F$ averaged over ten-update windows. Thin curves show three independent HARP training runs and the thick curve their mean. (b) Number of seeds, out of three, for which final selection meets $Q_{\max}\le0.03$ on independent test samples. The no-decay ablation uses prefix credit with $\alpha=1$.}\label{fig:repeated-learning-budget}\end{figure}

Figure~\ref{fig:repeated-learning-budget}(a) shows similar learning curves and final reliability scores $J_F$ across the three seeds. This consistency indicates that HARP can learn effective construction policies from different random initializations. Panel (b) tests whether those policies reliably produce useful final designs as the number of candidates increases. With $32$ candidates, HARP meets the test target for two seeds, while none of the alternatives does. With $200$ candidates, HARP meets it for all three seeds, compared with two without distance decay. These comparisons connect the feedback design to both stable learning and better candidate generation. The $\alpha=1$ comparison isolates the additional effect of distance weighting within this shared-history allocation.

\FloatBarrier

\section{Effects of the Design Choices on Decoding}\label{app:ablation}

Appendix~\ref{app:policy-quality} studies learning and candidate generation. Here we evaluate the final codes obtained with each design variant. Figure~\ref{fig:ablations-expanded} extends the ablations in Figure~\ref{fig:ablation} to additional rates and iteration limits. We use SPLIT-capable construction because it includes both extension and row splitting, allowing all three design choices to be evaluated within the same setting. Mean decoding work is measured at the SNR where each code reaches BLER $10^{-2}$.

\subsection{Prefix Reliability Feedback}

\begin{figure}[!htbp]\centering\includegraphics[width=.68\linewidth]{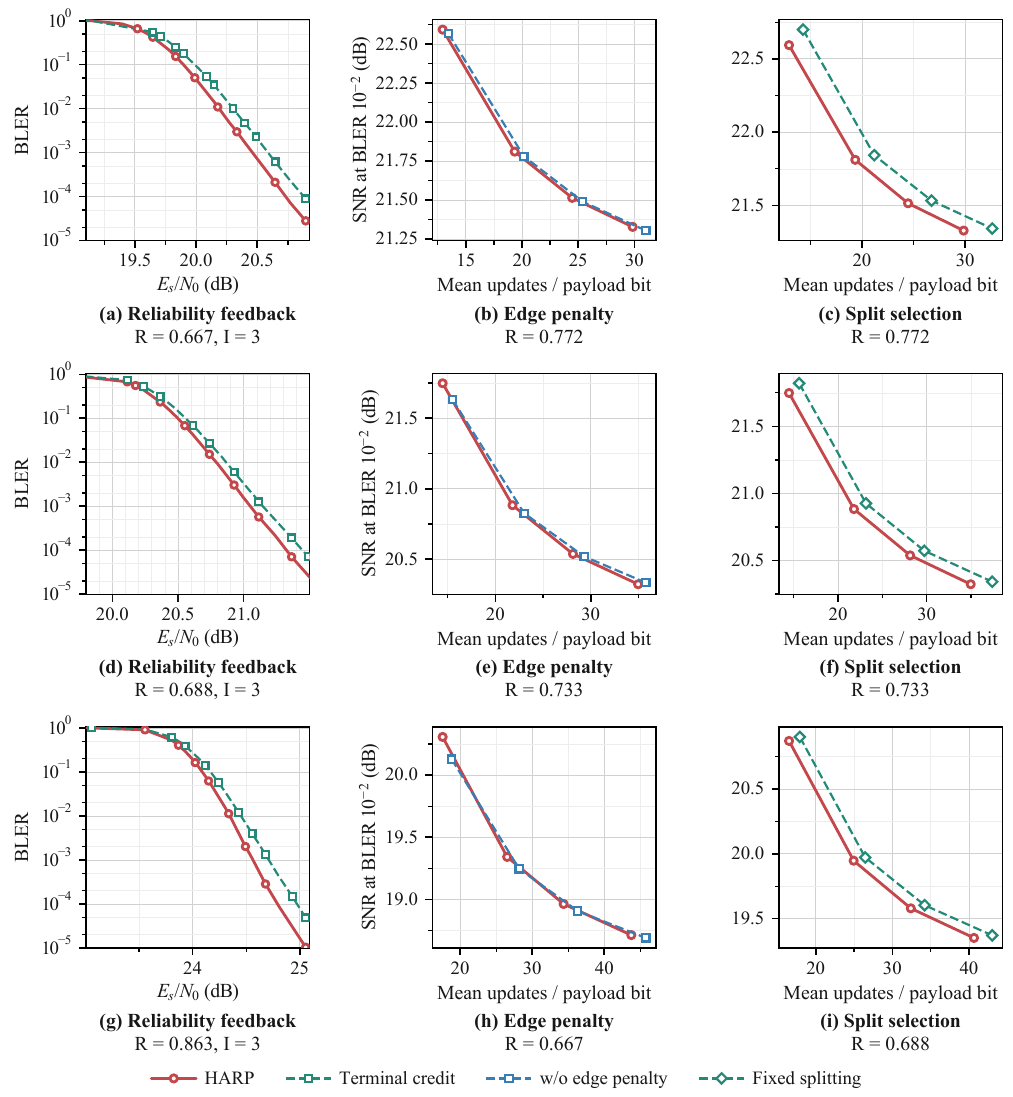}\caption{Effects of reliability feedback (left), the edge penalty (center), and learned splitting (right). HARP is compared with terminal credit, removal of the edge penalty, and fixed splitting, respectively. The BLER panels use three decoding iterations at the indicated rates. Each decoding-work curve connects three, five, seven, and ten iterations.}\label{fig:ablations-expanded}\end{figure}

Figure~\ref{fig:ablations-expanded}(a,d,g) compares prefix and terminal credit at $R=0.667$, $0.688$, and $0.863$, all with three decoding iterations. Prefix credit lowers the SNR needed to reach a given BLER at each rate. The candidate-quality improvements in Appendix~\ref{app:policy-quality} therefore extend to the selected codes: organizing reliability feedback along the shared construction history improves decoding across rates under a limited iteration budget.

\subsection{Edge Penalties and Learned Splitting}

The edge penalty encourages economical connections by charging the decisions that add them. The ablation omits this penalty consistently from training and candidate selection. Figure~\ref{fig:ablations-expanded}(b,e,h) shows its effect at three rates: HARP reduces mean edge updates while keeping the SNR thresholds close to those obtained without the penalty, especially at the larger iteration limits. This trade-off is useful when decoding computation is constrained: the penalty reduces the number of message updates while preserving similar reliability at a given SNR.

Learning the parent rows and execution order of SPLIT operations provides a second benefit. The fixed rule splits the four core rows at steps 4, 8, 12, and 16 in descending order of their initial degrees. It assigns alternating entries of each parent support to the child, and retains learned EXTEND decisions at the other steps. In Figure~\ref{fig:ablations-expanded}(c,f,i), HARP requires fewer edge updates and lower SNR than fixed splitting at each corresponding iteration limit. This gain spans all three rates. By choosing where and when to split as the graph evolves, HARP coordinates the splitting sequence with degree and connection decisions. The resulting codes improve reliability and decoding cost together.

\FloatBarrier

\section{Reliability and Decoding Work Across Operating Conditions}\label{app:results}

We first compare decoding reliability and computation under SPLIT and EXTEND across rates and iteration limits. We then use mutual information to examine how the learned graphs improve the information available to the decoder during successive iterations.

\subsection{SPLIT Decoding Performance and Complexity}

\begin{figure}[!htbp]\centering\includegraphics[width=.66\linewidth]{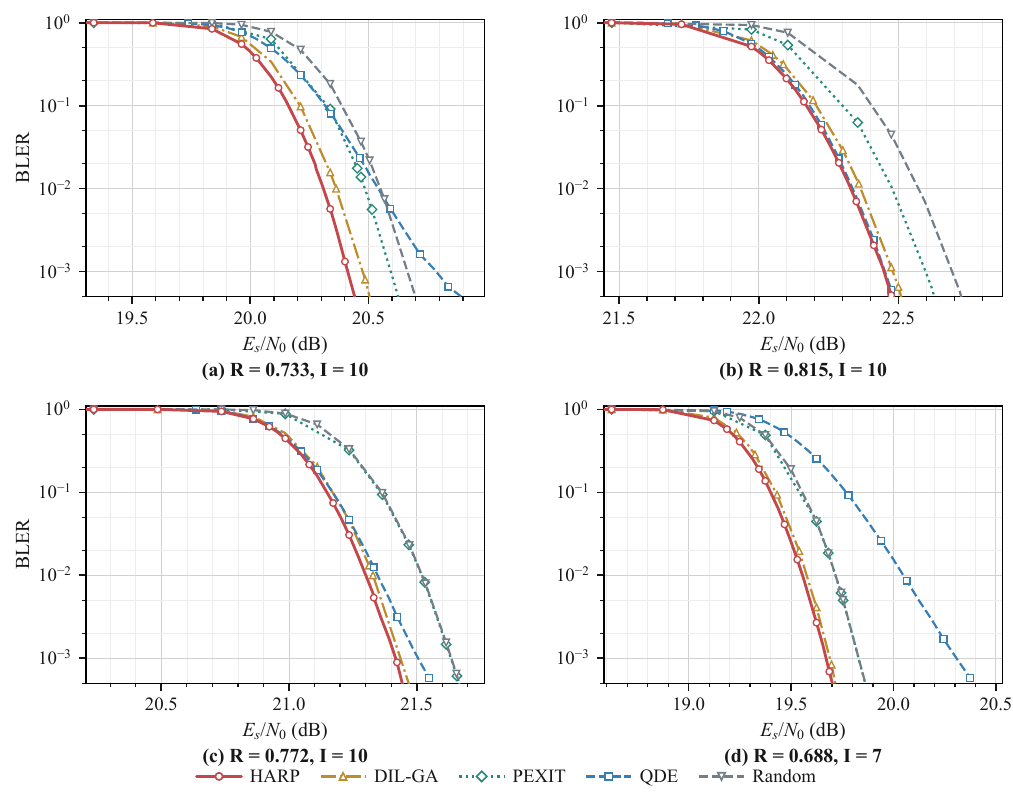}\caption{SPLIT decoding performance across rates and iteration limits. Panels (a--c) show BLER at $R=0.733$, $0.815$, and $0.772$ with ten iterations, respectively. Panel (d) shows BLER at $R=0.688$ with seven iterations. All methods share the channel and decoder settings within each panel.}\label{fig:split-rate-coverage}\end{figure}

Figure~\ref{fig:split-rate-coverage} complements Figure~\ref{fig:bler}(a,b) with SPLIT results at three higher rates with ten iterations and at $R=0.688$ with seven iterations. HARP reaches BLER $10^{-2}$ at lower SNR than all four baselines in each comparison. Its advantage over DIL-GA is more pronounced at $R=0.733$ and $R=0.815$, while the gains over QDE are particularly clear at $R=0.733$ and $R=0.688$. These comparisons extend HARP's reliability advantage beyond PEXIT and random construction to decoder-in-the-loop evolutionary search and gradient-based design. Together, the results demonstrate reliability improvements at multiple stages of the same construction trajectory. They support learning shared connections from finite-iteration decoding feedback to improve several rates within a compatible family, rather than optimizing a single code in isolation.

\begin{figure}[!htbp]\centering\includegraphics[width=.94\linewidth]{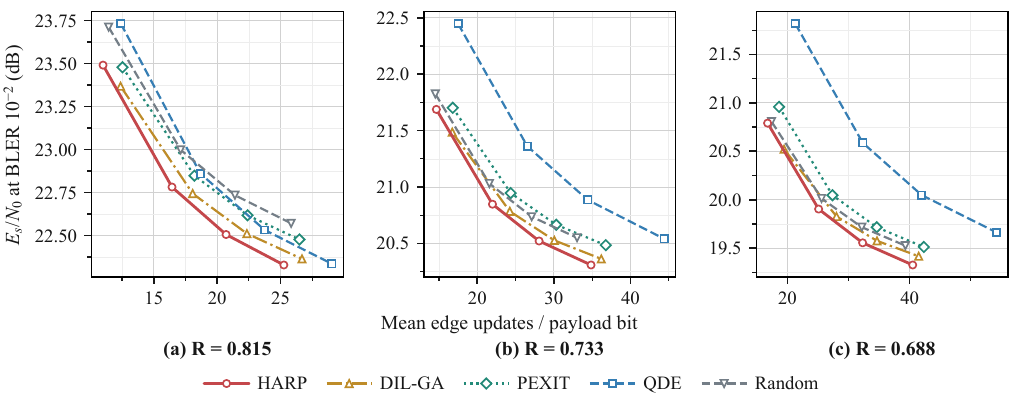}\caption{SPLIT reliability--complexity trade-offs at (a) $R=0.815$, (b) $R=0.733$, and (c) $R=0.688$. The axes show mean edge updates per payload bit and $E_s/N_0$ required for BLER $10^{-2}$. Each curve corresponds to a fixed code, with connected points at iteration limits of three, five, seven, and ten.}\label{fig:split-work-coverage}\end{figure}

Figure~\ref{fig:split-work-coverage} examines the decoding work associated with these reliability gains at $R=0.815$, $0.733$, and $0.688$, complementing Figure~\ref{fig:work}(a). Each curve corresponds to a fixed code evaluated at iteration limits of three, five, seven, and ten. The horizontal axis measures mean edge updates per payload bit at the SNR required for BLER $10^{-2}$. Within the common work range at each rate, HARP requires lower SNR than the baselines to achieve BLER $10^{-2}$ with the same mean decoding work. This comparison complements Figure~\ref{fig:split-rate-coverage} by accounting for decoding work: even where the BLER curves are close, HARP achieves comparable reliability with fewer mean edge updates. The learned codes thus use the available decoding work more effectively. Together with Figure~\ref{fig:work}(a), these results support coordinating reliability feedback and structural costs across the compatible family.

\FloatBarrier
\subsection{EXTEND Decoding Performance and Complexity}

\begin{figure}[H]\centering\includegraphics[width=.94\linewidth]{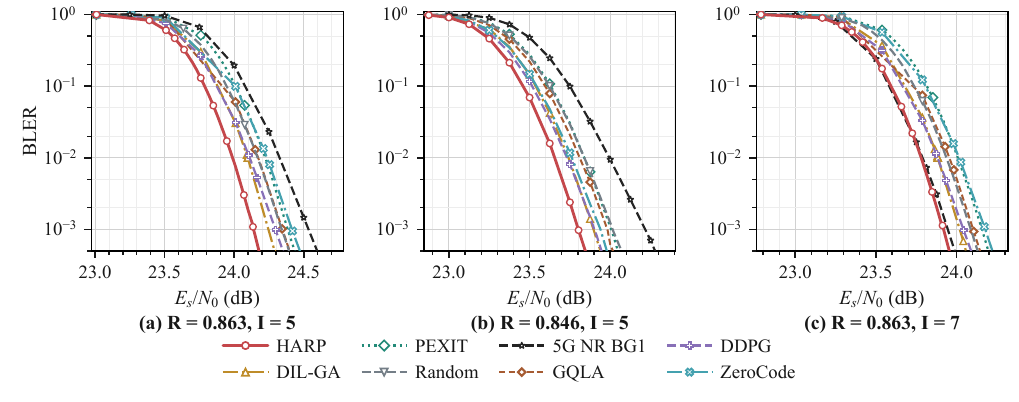}\caption{EXTEND decoding performance at (a) $R=0.863$ with five iterations, (b) $R=0.846$ with five iterations, and (c) $R=0.863$ with seven iterations. All panels include 5G NR BG1 with matched payload and transmitted blocklength. All methods share the channel and decoder settings within each panel.}\label{fig:extend-iteration-coverage}\end{figure}

Figure~\ref{fig:extend-iteration-coverage} extends the EXTEND comparisons in Figure~\ref{fig:bler}(c,d) to five iterations at $R=0.863$ and $0.846$, and to seven iterations at $R=0.863$. With five iterations, HARP requires lower SNR to reach BLER $10^{-2}$ than all competing constructors and 5G NR BG1 at both rates. With seven iterations, it remains ahead of the other constructors and achieves comparable performance to 5G NR BG1 near this target. Together with Figure~\ref{fig:bler}(c,d), these results demonstrate the effectiveness of HARP's construction policy in EXTEND, improving finite-iteration reliability at multiple stages of the compatible family.

\begin{figure}[H]\centering\includegraphics[width=.66\linewidth]{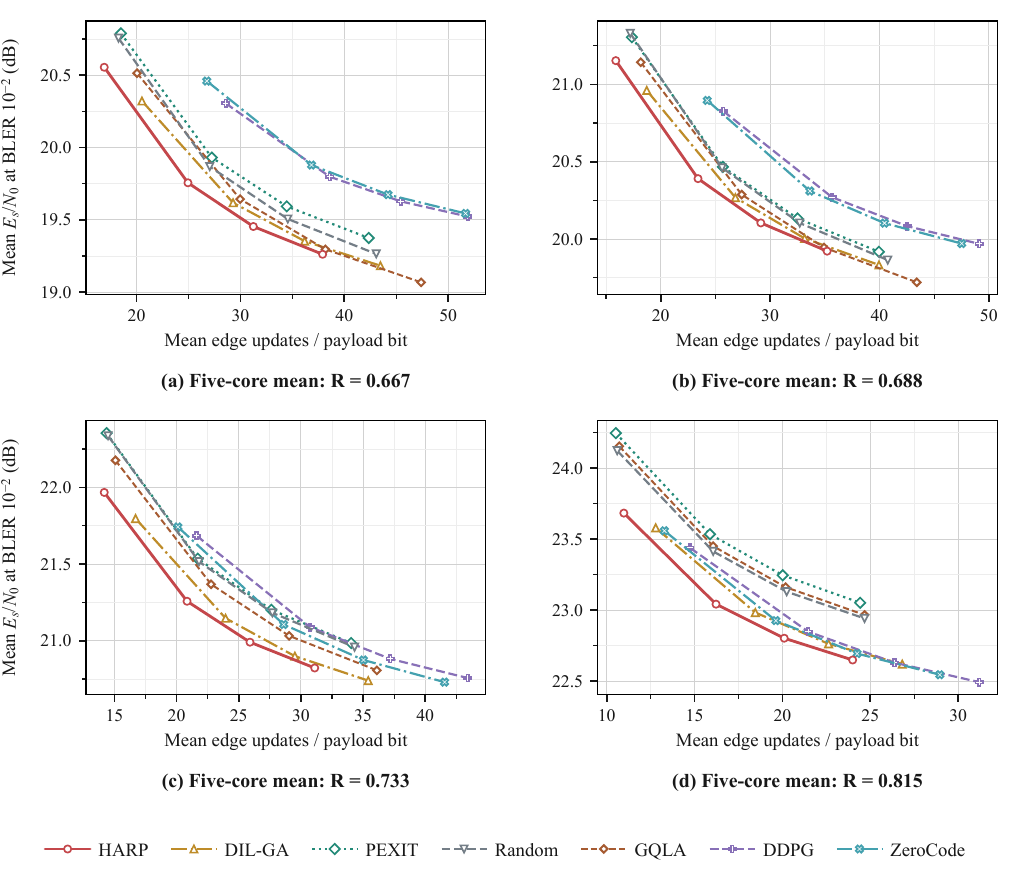}\caption{EXTEND reliability--complexity trade-offs averaged over five cores at (a) $R=0.667$, (b) $R=0.688$, (c) $R=0.733$, and (d) $R=0.815$. The axes show the equally averaged mean edge updates per payload bit and SNR required for BLER $10^{-2}$, computed separately for each core. Connected points correspond to iteration limits of three, five, seven, and ten.}\label{fig:extend-work-coverage-mean}\end{figure}

We next examine whether the reliability--complexity benefits extend across different core structures. Figure~\ref{fig:extend-work-coverage-mean} compares seven constructors across five different core matrices at $R=0.667$, $0.688$, $0.733$, and $0.815$. Each method constructs and selects a family separately for each core, with the core held fixed during construction. The comparisons follow the same lifting and decoding procedures. For each rate and iteration limit, we first determine the SNR required for BLER $10^{-2}$ and the corresponding mean work for each core, then average both quantities equally over the five cores.

Across the shared mean-work range at all four rates, HARP reaches the target BLER at a lower average SNR than the competing curves. This consistent advantage in the five-core averages extends Figure~\ref{fig:work} and supports the robustness of HARP's construction strategy to changes in the core matrix.

\FloatBarrier
\subsection{Mutual Information During Decoding}
\label{app:decoding-mi}

To understand how the learned graphs support reliable decoding, we next examine their iterative message passing. Whereas BLER measures the final decoding outcome, mutual information tracks how informative the messages become about the transmitted payload bits after each iteration. Let $L_{\mathrm{ch}}$ be a bit's channel log-likelihood ratio (LLR) and $L_{\mathrm{app}}^{(i)}$ its a posteriori (APP) LLR after iteration $i$. The APP LLR combines the channel observation with messages passed through the graph. To examine the added message contribution, we subtract the bit's own channel LLR and obtain the extrinsic LLR:
\begin{equation}\label{eq:extrinsic-llr}
L_{\mathrm{ext}}^{(i)}=L_{\mathrm{app}}^{(i)}-L_{\mathrm{ch}}.
\end{equation}
Before decoding ($i=0$), $L_{\mathrm{app}}^{(0)}=L_{\mathrm{ch}}$ and $L_{\mathrm{ext}}^{(0)}=0$.

For each type of LLR, mutual information quantifies how well it distinguishes the transmitted bit values. Let $X\in\{0,1\}$ denote the transmitted bit. We group LLR values into bins and let $Q$ denote the bin containing an observed value. The empirical joint probability $\hat p(x,q)$ is the fraction of observations with bit $x$ and bin $q$, with marginal probabilities $\hat p_X(x)$ and $\hat p_Q(q)$. The mutual information estimate, in bits, is
\begin{equation}\label{eq:empirical-mi}
\widehat I(X;Q)=
\sum_{(x,q):\,\hat p(x,q)>0}\hat p(x,q)
\log_2\frac{\hat p(x,q)}{\hat p_X(x)\hat p_Q(q)}.
\end{equation}
We calculate it separately for APP and extrinsic LLRs after each iteration, using $32{,}768$ frames for each constructed code and fifteen iterations without early stopping. Higher values indicate more information about the transmitted bit.

\begin{figure}[H]\centering\includegraphics[width=.74\linewidth]{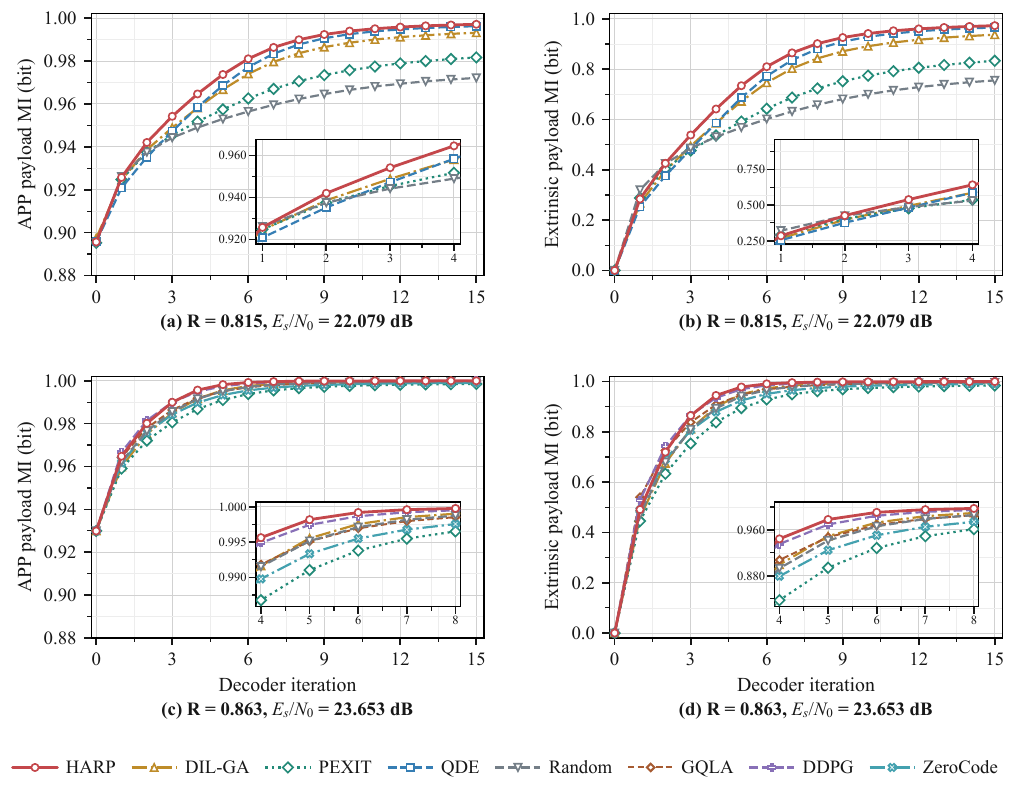}\caption{Payload mutual information at initialization and after each of fifteen decoding iterations. The top row shows SPLIT and the bottom row shows EXTEND. The left column shows APP and the right column shows extrinsic mutual information. Insets show iterations 1--4 for SPLIT and 4--8 for EXTEND.}\label{fig:mi-definitions-both}\end{figure}

Figure~\ref{fig:mi-definitions-both} compares constructors at matched rate and SNR: $R=0.815$ and $E_s/N_0=22.079$ dB for SPLIT, and $R=0.863$ and $E_s/N_0=23.653$ dB for EXTEND. In SPLIT, HARP has higher APP and extrinsic mutual information than the competing curves from the second iteration onward. In EXTEND, both quantities are higher from the fourth iteration onward, as the insets in panels (c,d) show. The extrinsic-information advantage indicates that the learned connections convey more information beyond each bit's own channel observation. Together with the higher APP mutual information, this supports the role of HARP's graph construction in improving message passing within a limited number of iterations, consistent with the BLER improvements in Figure~\ref{fig:bler}.

\FloatBarrier\end{document}